\documentclass{iopjournal}
\usepackage{cite}
\usepackage{amsmath,amssymb,amsfonts}
\usepackage{tikz}
\usepackage{graphicx,booktabs,multirow,adjustbox}

\tikzset{
	panel label/.style={
		anchor=north west,
		font=\bfseries\normalsize,
		text=black,
		fill=none,
		inner sep=1pt,
		overlay
	}
}

\newsavebox{\panelbox}

\newcommand{\paneloverlay}[2]{%
	\begingroup
	\sbox{\panelbox}{#1}%
	\begin{tikzpicture}
		\node[
		anchor=south west,
		inner sep=0,
		outer sep=0
		] (img) at (0,0) {\usebox{\panelbox}};
		\begin{scope}[
			x={(img.south east)},
			y={(img.north west)}
			]
			#2
		\end{scope}
	\end{tikzpicture}%
	\endgroup
}

\begin{document}
\articletype{Paper}
\title{Neutron Fluence-Dependent Photoluminescence Response of Nitrogen-Vacancy Centers in Diamond}

\author{L. Shoen$^{1}$\orcid{0009-0008-1171-2931}, L. Lewis$^{2}$\orcid{0009-0007-5339-6706}, J. Remy$^{1}$\orcid{0009-0003-9295-8688}, Y. Tong$^{3}$\orcid{0009-0003-3696-5840}, R. Vidrio$^{3}$\orcid{0000-0001-7058-1195}, J. T. Choy$^{3}$\orcid{0000-0002-8689-3801}, L. R. Cao$^{1,*}$\orcid{0000-0003-4018-9496}}

\affil{$^1$ Department of Mechanical and Aerospace Engineering, The Ohio State University, Columbus, United States of America}

\affil{$^2$ Department of Chemistry and Biochemistry, The Ohio State University, Columbus, United States of America}

\affil{$^3$ Electrical and Computer Engineering, University of Wisconsin-Madison, Madison, United States of America}

\affil{$^*$ Author to whom any correspondence should be addressed.}

\email{cao.152@osu.edu}


\begin{abstract}
	Neutron-induced lattice damage in nitrogen-rich diamond can promote the formation of optically active nitrogen-vacancy (NV) centers following thermal annealing, providing a potential basis for passive neutron-fluence sensing. In this work, type Ib high-pressure high-temperature diamond samples containing \(<200~\mathrm{ppm}\) nitrogen were irradiated using fission-spectrum neutrons at two positions of the Ohio State University Research Reactor over total neutron fluences ranging from \(10^{9}\) to \(10^{17}\,\mathrm{n\,cm^{-2}}\). Following irradiation and annealing at \(800\,^{\circ}\mathrm{C}\), the samples were characterized using confocal photoluminescence (PL), Raman spectroscopy, optically detected magnetic resonance (ODMR), and electron paramagnetic resonance (EPR). Experimental measurements were complemented by spectrum-weighted displacement-per-atom calculations and Monte Carlo simulations of carbon primary knock-on atoms. The PL response exhibited a power-law dependence on neutron fluence, with fitted exponents of 0.315 (\(R^2=0.991\)) and 1.075 (\(R^2=0.999\)) for two different irradiation sites, i.e., the Rabbit and Auxiliary Irradiation Facility (AIF), respectively. At a common fluence of \(10^{15}\,\mathrm{n\,cm^{-2}}\), the AIF samples exhibited approximately 106\% higher PL intensity, compared with an approximately 78\% increase in calculated displacement production. EPR measurements confirmed an approximately linear increase in NV$^{-}$ concentration with neutron fluence, with estimated concentrations ranging from 0.14--0.394~ppm at $10^{16}$ to 0.79--2.90~ppm at $10^{17}\,\mathrm{n\,cm^{-2}}$, depending on the calibration method. Carbon recoil kinetic-energy production was approximately 1.92 times greater per source neutron for the AIF spectrum. ODMR contrast decreased approximately linearly from 4.62\% to 3.45\% across the AIF fluence range, while the area-normalized diamond Raman response at \(1332\,\mathrm{cm^{-1}}\) also decreased with increasing fluence. These results demonstrate a fluence-dependent optical response and emphasize the importance of neutron spectral characteristics and defect evolution in developing fluorescence-based diamond neutron dosimetry.
\end{abstract}

\section{Introduction}
\label{sec:introduction}
\begin{figure}[!t]
	\centering

	\begin{minipage}[c]{0.48\linewidth}
		\centering
		\paneloverlay{\includegraphics[
		width=\linewidth,
		trim={2cm 7cm 4cm 7cm},
		clip
		]{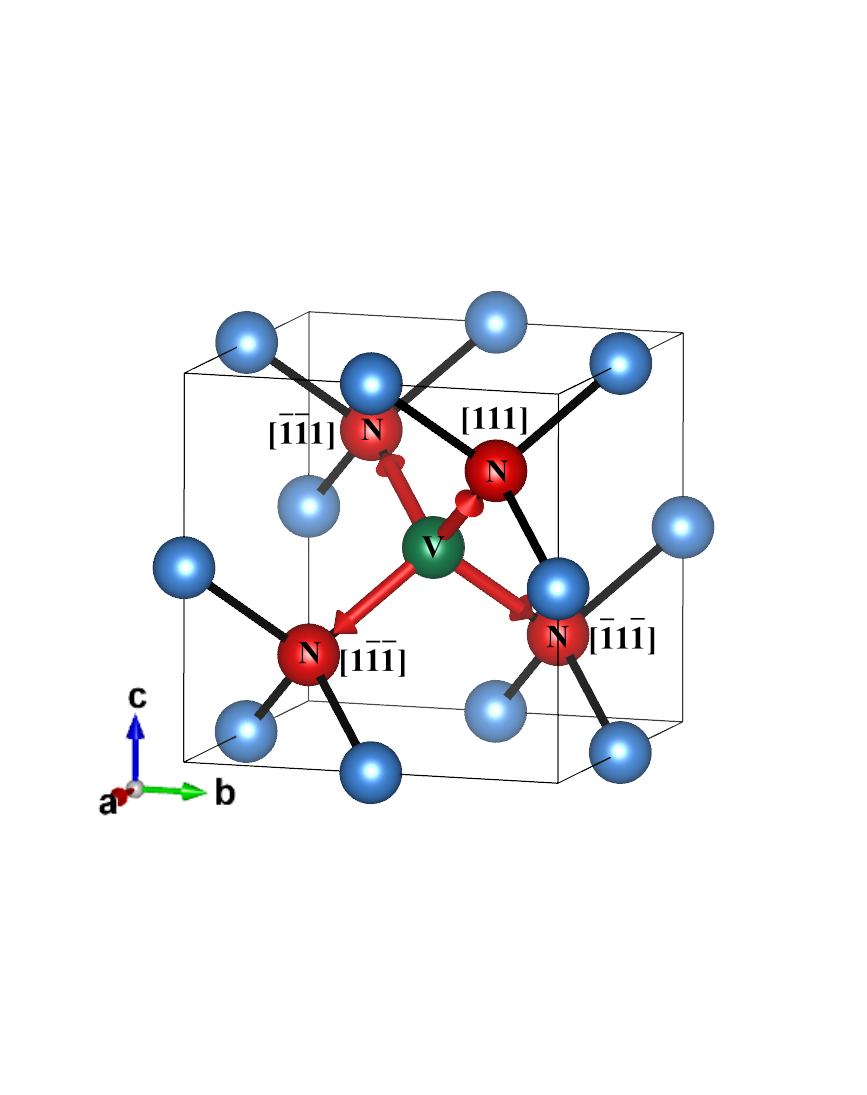}}{%
    \node[panel label] at (0.02,0.98) {(a)};
}
	\end{minipage}
	\hfill
	\begin{minipage}[c]{0.48\linewidth}
		\centering
		\paneloverlay{\includegraphics[
		width=\linewidth
		]{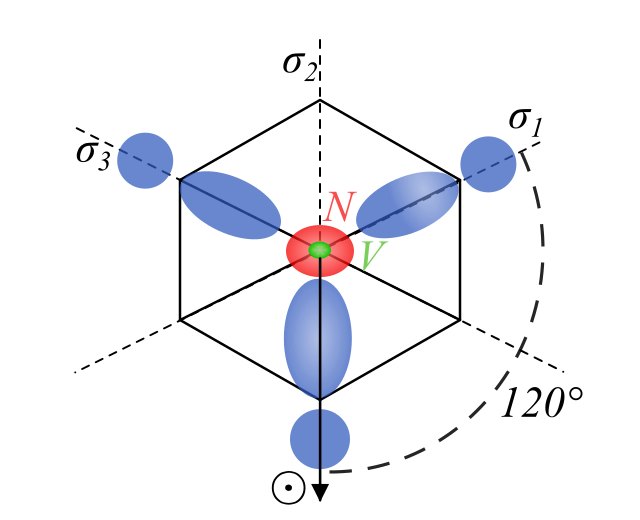}}{%
    \node[panel label] at (0.02,0.98) {(b)};
}
	\end{minipage}

	\caption{(a) Schematic illustration of an NV center
		in a diamond lattice consisting of substitutional
		nitrogen (red), vacancy (green), and carbon atoms
		(blue). The direction of the arrow represents the dipole
		induced by charge redistribution in the NV center.
		(b) Threefold $C_{3v}$ symmetry of the NV center,
		showing the neighboring carbon orbitals arranged
		at $120^\circ$.}

	\label{fig:crystal}
\end{figure}

A passive detector that combines radiation hardness, high-temperature resistance, immunity to electromagnetic interference, and millimeter-scale dimensions could be useful for diagnostics in fission and fusion devices. Such a detector could enable high-density deployment in geometrically constrained regions to map the spatial distribution of fast neutrons. The diamond detector studied here uses optical readout of neutron-induced point defects, distinguishing it from conventional CVD diamond and other wide-bandgap semiconductor radiation detectors that rely on ionization-based charge collection, and could meet most of these demands. Localized centers of electron spins in solid crystalline lattice structures allow for applications in quantum sensing \cite{Taylor2008DiamondSensor,Dolde2011ElectricField,Kucsko2013Thermometry,Staudacher2013NMR,Jarmola2021Gyroscope,Zalieckas2024MicroRNA}, magnetometry \cite{Maze2008NVMagnetometry,Pham2011NVImaging,
Sengottuvel2022WideField,Magaletti2024Polarimetric,
Herb2025TransientMagnetometry}, device fault detection/diagnostics \cite{Forneris2018DefectiveDiamond,Tetienne2017Graphene,Scholten2022Photovoltaic,Garsi2024IntegratedCircuit}, and quantum computing \cite{Dolde2014Entanglement,Rong2015QuantumGates,Nakazato2022ErrorCorrection}. Nitrogen-vacancy (NV) centers are optically active, naturally occurring point defects that can exist in diamonds containing substitutional nitrogen. In the diamond crystal lattice, the NV point defect occurs when two adjacent carbon atoms are replaced by a nitrogen and a vacancy \cite{Davies1976VibronicBand} (Fig.~\ref{fig:crystal}).  When excited by a green laser, NV centers emit fluorescence; hence, these impurities are called color centers, due to their characteristic emission spectrum. The NV color center manifests in two distinct configurations, the negatively charged NV\(^{-}\) and the neutral NV\(^{0}\). The NV\(^{-}\) color center is the primary focus in sensing applications due to its more desirable quantum properties, such as spin-state readout at room temperature \cite{Gruber1997SingleDefect,Hanson2006RoomTemperature}, nanoscale magnetic-field sensitivity \cite{Taylor2008DiamondSensor,Maze2008NVMagnetometry}, and long spin coherence time \cite{Hanson2006RoomTemperature,BarGill2013Coherence}. The NV\(^{0}\) color center is optically active and exhibits broadband luminescence; however, practical utility of the defect in quantum sensing has thus far been limited compared with that of NV\(^{-}\) since it has no spin dependence fluorescence \cite{Chen2015ChargeManipulation,Barson2019NV0FineStructure,Felton2008NV0EPR}.
 Radiation, such as heavy ions, neutrons, or electrons, can transfer sufficient energy to displace carbon atoms within the crystal lattice, creating a controlled concentration of additional vacancies \cite{Nobauer2013Irradiation}. Upon annealing, these vacancies can diffuse and combine with lone nitrogen impurities, forming new NV centers \cite{Davies1976VibronicBand}. For the efficient generation of a high density of NV centers, a correspondingly high nitrogen concentration is desired. Commercially mature high-pressure high-temperature (HPHT) crystal manufacturing allows for synthesis of substitutional nitrogen throughout the sample during the growth process, producing type Ib material.

The aim of this work is to investigate the relationship between a broad range of fission spectrum neutron fluences, calculated displacement damage, and the optical response of NV centers in commercial nitrogen-rich (\(<200~\mathrm{ppm}\) N) type Ib diamond samples toward potential applications in fluorescence-based neutron dosimetry. This study investigates the relationship between neutron-induced displacement damage and photoluminescence (PL) across a broad fluence range \(10^{9}\text{--}10^{17}~\mathrm{n/cm^{2}}\), supporting the potential development of a temperature-resistant neutron dosimeter for harsh nuclear fission or fusion environments. Other conventional neutron sensors may undergo physical deterioration, exhibit reduced performance or sensitivity, or experience temperature-dependent signal degradation under nuclear reactor operating conditions \cite{Wang2025HarshNeutronDetectors,Filliatre2023FissionChambers,Boatner2013Scintillators,Moll2018SiliconDamage}.
The existing light water reactor fleet relies almost entirely on metal- and gas-based neutron flux detectors, which operate at about $300\,^\circ\mathrm{C}$, gamma dose rates up to $1000\,\mathrm{Mrad/h}$, and neutron fluxes of about $5 \times 10^{13}\,\mathrm{n/cm^2\cdot s}$. Gas-filled detectors, such as proportional counters, ionization chambers, and fission chambers, are used for neutron flux monitoring across the source, intermediate, and power ranges of reactor operation. Self-powered neutron detectors produce their signal through neutron activation of an emitter metal such as rhodium or vanadium, collecting the electrons from its beta decay directly as a current.
 The proposed diamond dosimeter takes a different approach and uses radiation damage itself as the signal. Previous studies have extensively investigated NV-center formation through electron irradiation \cite{Capelli2019ElectronAnnealing,Ishii2022ElectronBeam,Li2023NitrogenFluence}, while neutron irradiation has received comparatively less attention, particularly regarding the relationship between reactor-spectrum neutron fluence, displacement damage, and photoluminescence over a broad fluence range \cite{Nobauer2013Irradiation,Kollarics2022UltrahighNV}.
 Furthermore, this work includes complementary characterization techniques, such as Raman spectroscopy, electron paramagnetic resonance (EPR), and optically detected magnetic resonance (ODMR) to investigate irradiation-induced lattice damage and changes in NV-center/NV ensemble properties.

\section{Methods}

\subsection{Sample Selection}
To properly evaluate the photoluminescence and quantum properties of NV centers, careful consideration must be given to the properties of the host matrix. Preservation of the optical and spin coherence properties of the NV center, mitigation of background fluorescence, and suitability for room-temperature measurements are central criteria in sample selection. Diamond, a wide-bandgap (5.5 eV), \cite{Greentree2008_DiamondPhotonics}, optically transparent material with a well-established manufacturing base, serves as the host lattice for NV centers examined in this study. Commercially available HPHT single-crystal diamond plates with standardized defect concentrations were selected for use in this study. During the crystal growth process, nitrogen contamination is intentionally introduced in the growth capsule \cite{Kiflawi2002_HPHTImpurities}, forming isolated substitutional nitrogen (Ns). The nitrogen-rich diamonds, denoted as Type Ib crystals, have typical Ns concentrations of $\sim$10--300~ppm. The nitrogen-rich ($<200$~ppm) diamond samples, purchased from Element Six, are $3.0 \times 3.0 \times 0.3~\mathrm{mm}$ plates with $\langle 100 \rangle$ top face orientation. One face of the plate is polished, (Ra $<30$ nm), while the reverse side remains unpolished. The manufacturer specifies a nitrogen concentration
below $200~\mathrm{ppm}$ and indicates that the
HPHT diamond plates typically consist of
approximately 80\% single-sector $\{100\}$ material.
However, the spatial distribution of substitutional
nitrogen was not specified by the manufacturer
and was not independently characterized in
this study. Furthermore, a non-zero NV center concentration is expected to exist within the non-irradiated HPHT diamond samples. The initial NV center concentration was neither specified by the manufacturer nor independently quantified in this study.

\subsection{Neutron Irradiation}
\begin{figure}[!t]
	\centering

	\begin{minipage}[c]{0.48\linewidth}
		\centering
		\paneloverlay{\includegraphics[
		width=\linewidth,
		keepaspectratio
		]{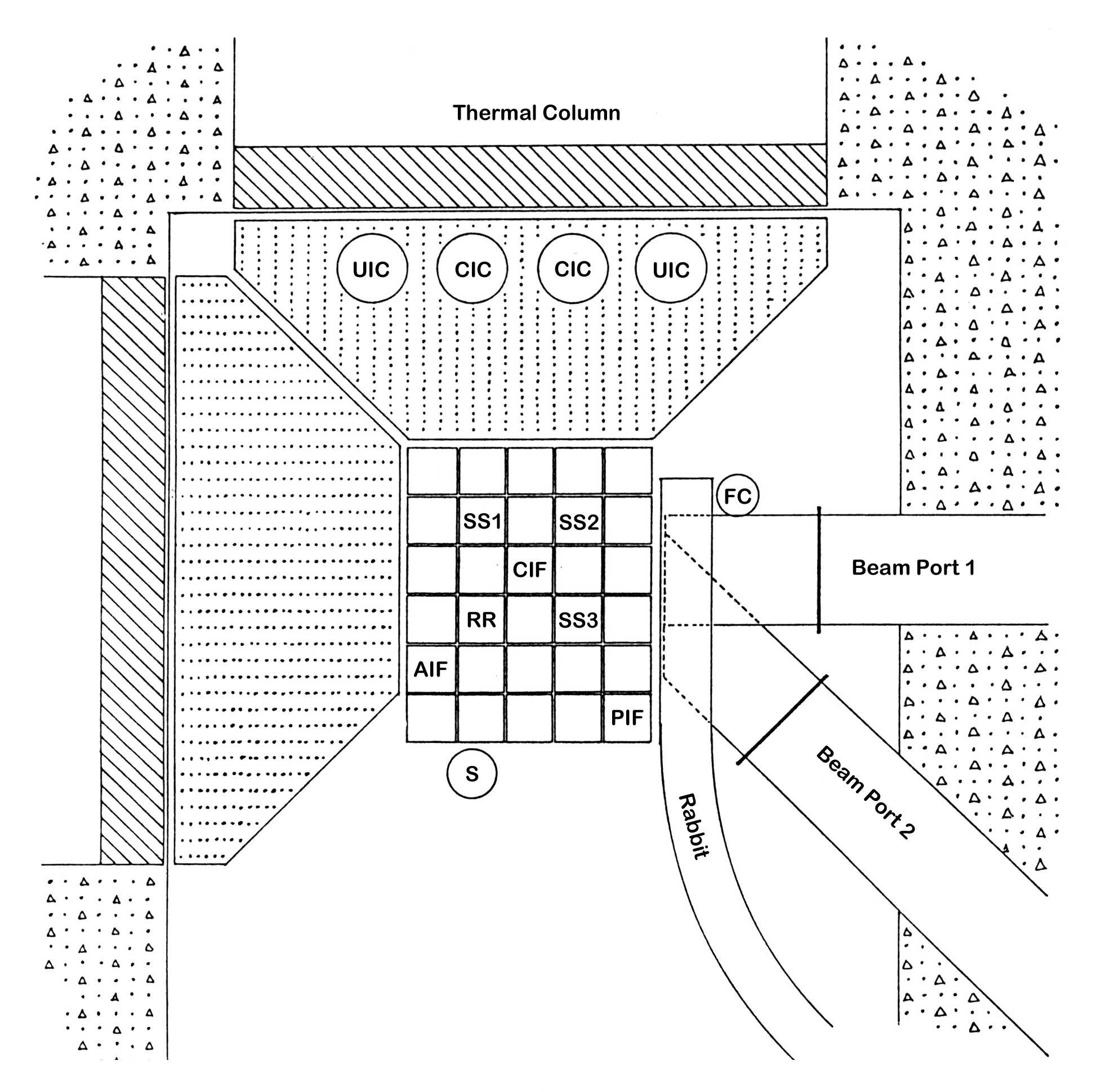}}{%
    \node[panel label] at (0.02,0.98) {(a)};
}
	\end{minipage}
	\hfill
	\begin{minipage}[c]{0.48\linewidth}
		\centering
\paneloverlay{%
	\includegraphics[
	width=\linewidth,
	keepaspectratio
	]{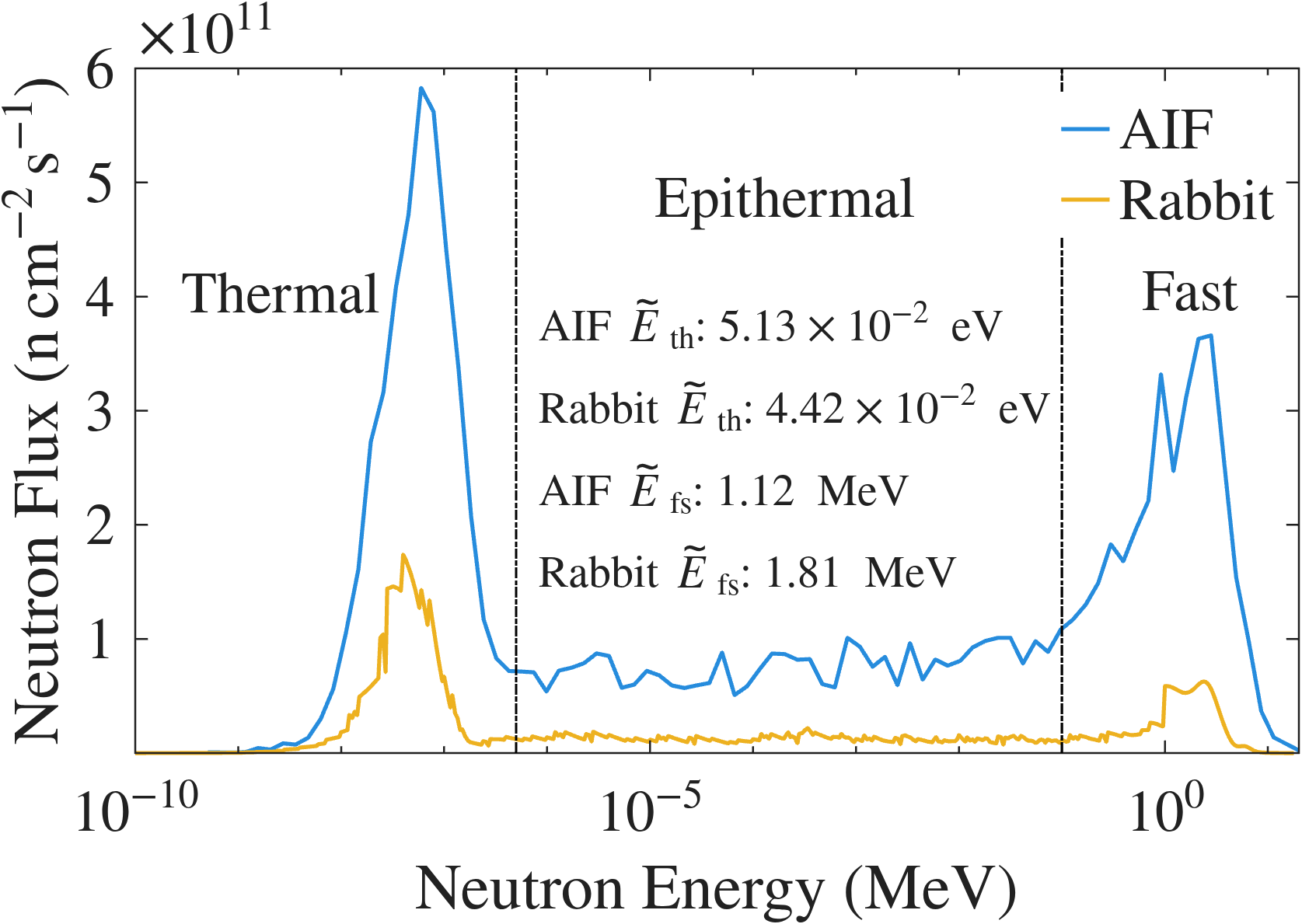}
}{%
	\node[panel label] at (0.00,1.05) {(b)};
}
	\end{minipage}

	\caption{(a) Reactor layout showing the Auxiliary
		Irradiation Facility (AIF) and pneumatic transport
		facility (Rabbit). (b) Corresponding experimental
		neutron energy spectra for the AIF and Rabbit
		irradiation positions.
		$\widetilde{E}_{\mathrm{th}}$ denotes the median
		neutron energy of the thermal region and
		$\widetilde{E}_{\mathrm{fs}}$ denotes the median
		neutron energy of the fast region.}

	\label{fig:aif_rabbit_stacked}
\end{figure}

Neutron irradiation was conducted at The Ohio State University Research Reactor (OSURR) at the AIF and Pneumatic Transport System (PTS or Rabbit). The AIF is a vertical dry tube that extends from above the reactor pool down into a position in the core grid along the south edge of the core, outlined in Fig.~\ref{fig:aif_rabbit_stacked}. The 2.5-in-diameter AIF provides a total neutron flux of \(1.1\times10^{13}~\mathrm{n\,cm^{-2}\,s^{-1}}\), of which approximately 48\% is thermal, corresponding to a thermal neutron flux of \(5.1\times10^{12}~\mathrm{n\,cm^{-2}\,s^{-1}}\) and an epithermal-Cadmium cutoff flux of \(5.5\times10^{12}~\mathrm{n\,cm^{-2}\,s^{-1}}\). The Rabbit facility provides a total neutron flux of \(3.3\times10^{12}~\mathrm{n\,cm^{-2}\,s^{-1}}\), of which approximately 71\% is thermal, corresponding to a thermal neutron flux of \(2.4\times10^{12}~\mathrm{n\,cm^{-2}\,s^{-1}}\) and an epithermal-Cadmium cutoff flux of \(9.4\times10^{11}~\mathrm{n\,cm^{-2}\,s^{-1}}\). The corresponding neutron experimental energy spectra \cite{OSURR_RabbitSpectrum_2025} can be observed in Fig.~\ref{fig:aif_rabbit_stacked}.
Eight irradiation groups were used, with two diamond samples assigned to each group. The Rabbit facility groups received neutron fluences of \(1\times10^{9}\), \(1\times10^{11}\), \(1\times10^{13}\), and \(1\times10^{15}~\mathrm{n\,cm^{-2}}\), while the AIF groups received fluences of \(1\times10^{15}\), \(1\times10^{16}\), \(5\times10^{16}\), and \(1\times10^{17}~\mathrm{n\,cm^{-2}}\). The AIF irradiations were conducted at full reactor power, 450 kW(th). The Rabbit facility allowed precise control of irradiation durations, which was used in combination with decreased reactor power to achieve lower fluences
(Rabbit: $10^{9}~\mathrm{n\,cm^{-2}}$ at $20~\mathrm{W}$ for $7~\mathrm{s}$; $10^{11}$ at $500~\mathrm{W}$ for $27~\mathrm{s}$; $10^{13}$ at $50~\mathrm{kW}$ for $27~\mathrm{s}$; and $10^{15}$ at $450~\mathrm{kW}$ for $303~\mathrm{s}$). Each irradiation was conducted at ambient temperature.

In order to be displaced in a collision event, the lattice atom must receive a minimum amount of energy. Crystalline carbon, particularly diamond, exhibits a high, non-uniform, angular-dependent displacement energy.
The threshold displacement energy ($E_d$) of carbon
in diamond has been experimentally reported to vary from $37.5$ to $47.6~\mathrm{eV}$ depending on
crystallographic direction \cite{Koike1992Displacement}.
However, molecular dynamics simulations have suggested a higher effective average displacement energy of approximately $70~\mathrm{eV}$ when accounting for displacement probabilities and recombination \cite{Delgado2011Diamond}. For this study,
an effective threshold displacement value of $E_d=69.28~\mathrm{eV}$ was
adopted (DXS-2018 JEFF-3.3), consistent with commonly reported values
for diamond \cite{Konobeyev2019ArcDpa}. This value is a parameter of the evaluated displacement-damage model rather than a direct measurement of the threshold displacement energy in the diamond samples, which was outside the scope investigated here. In an ideal head-on elastic collision, a neutron must possess an energy greater than 244 eV in order to displace an average
 C-12 atom. The first neutron-displaced carbon atom, known as the primary knock-on atom (PKA), departs from its original lattice site with some imparted energy and begins creating a damage cascade in the lattice if energy is sufficient. There are two primary mechanisms for PKA energy loss, nuclear stopping, which describes energy transfer through collisions between the PKA and lattice atoms, and electronic stopping power, which describes the energy loss due to electronic excitation and ionization. In most cases, at PKA energies of $>10^{3}\,\mathrm{eV}$, energy loss is dominated by elastic collisions (nuclear stopping). However, at PKA energies of $>10^{4}\,\mathrm{eV}$, the fraction of total energy loss due to electronic stopping increases.

\begin{figure}[htbp]
	\centering

	\makebox[\linewidth][c]{%
		\begin{minipage}[t]{0.60\linewidth}
			\vspace{0pt}
			\centering

			\includegraphics[
			width=\linewidth
			]{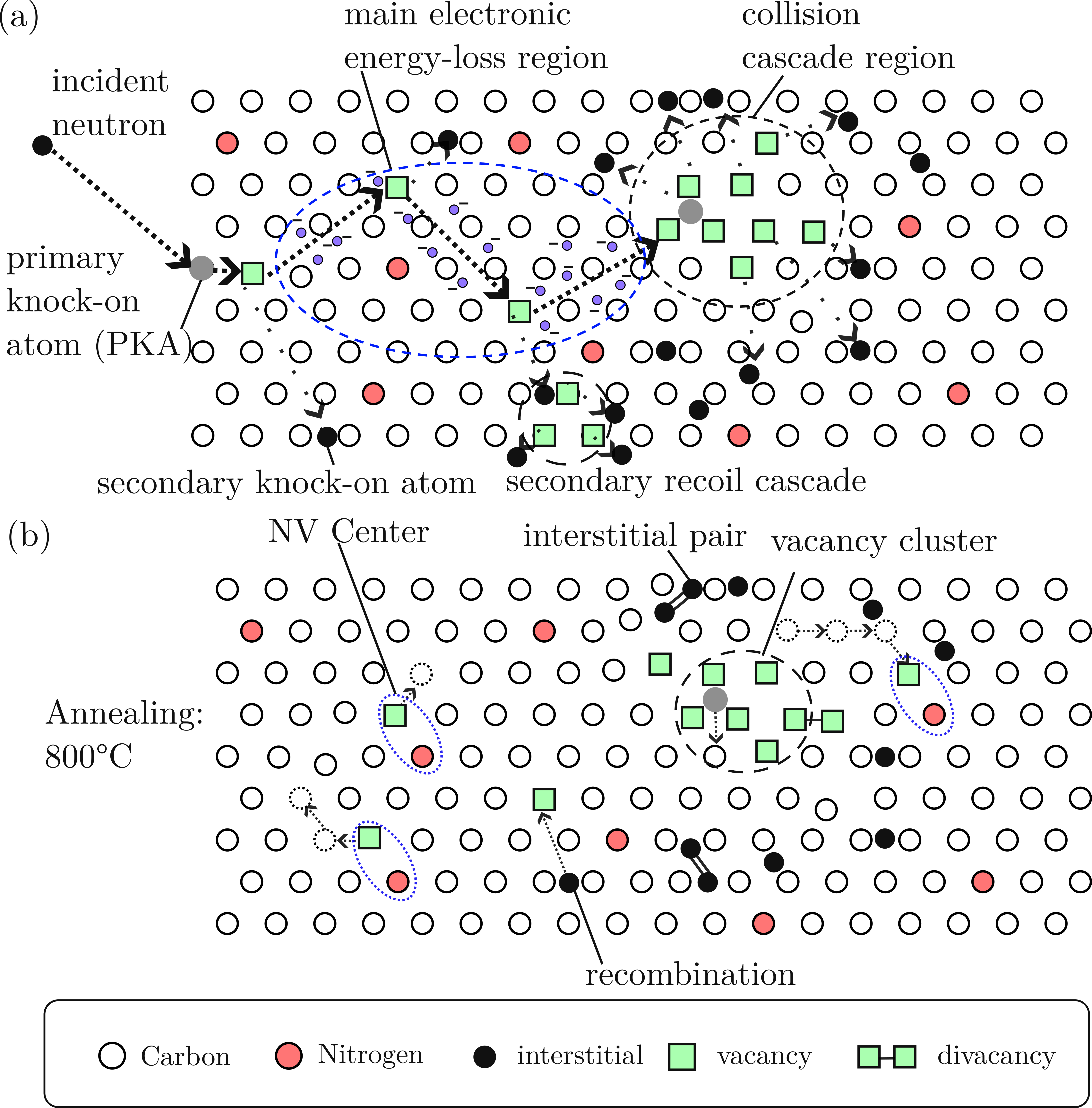}

		\end{minipage}%
		\hfill%
		\begin{minipage}[t]{0.38\linewidth}
			\vspace{0pt}
			\centering

			\paneloverlay{%
				\includegraphics[
				width=\linewidth
				]{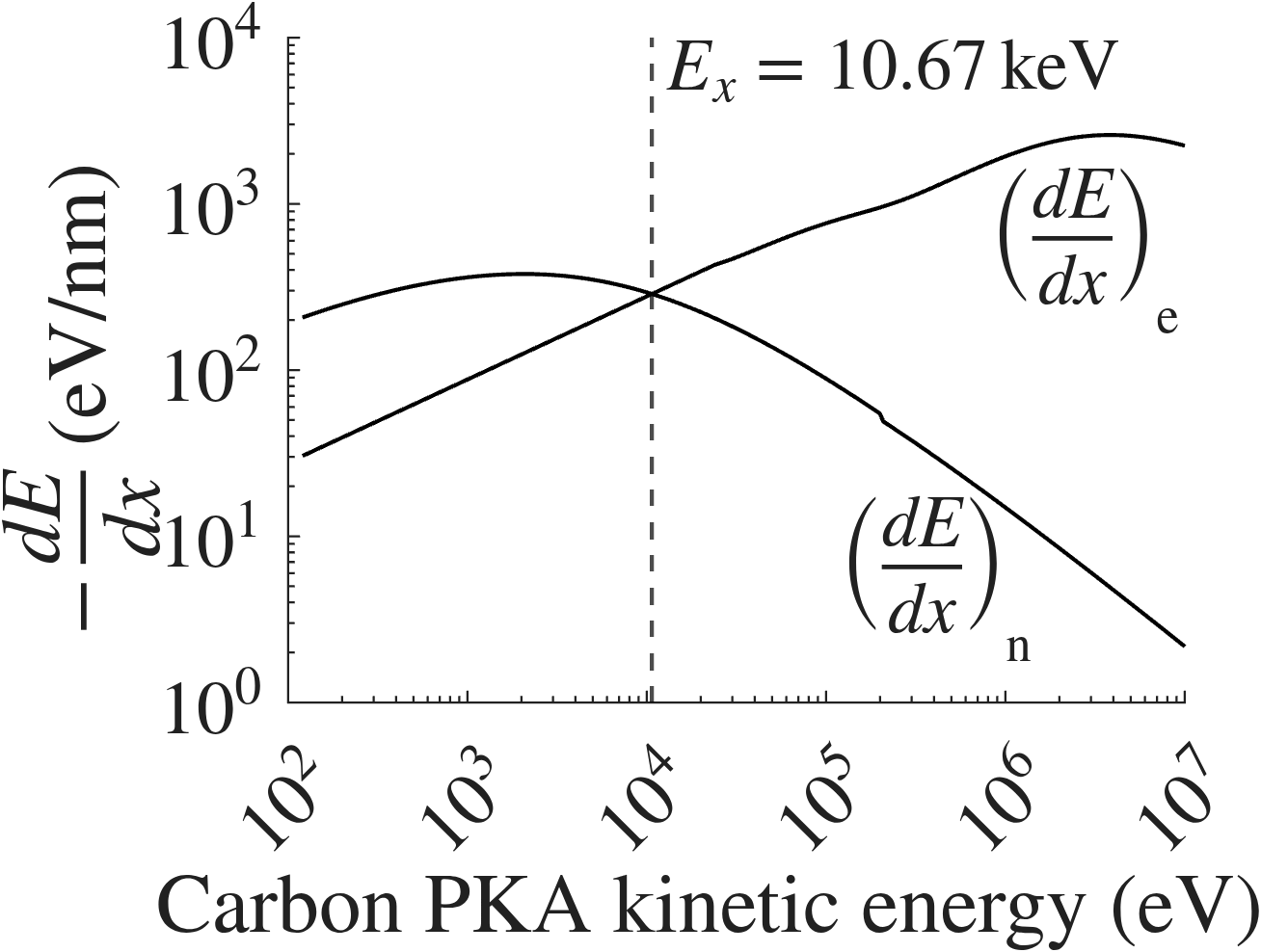}
			}{%
				\node[panel label]
				at (0.00,0.98) {(c)};
			}

			\par\vspace{0.40cm}

			\paneloverlay{%
				\begin{minipage}{\linewidth}
					\centering
					
\begingroup
\begin{minipage}[c][0.7554\linewidth][c]{\linewidth}
\centering
\renewcommand{\arraystretch}{1.05}
\setlength{\tabcolsep}{1pt}
\setlength{\aboverulesep}{1pt}
\setlength{\belowrulesep}{1pt}
\fontsize{10pt}{10.5pt}\selectfont

\begin{adjustbox}{
    max width=\linewidth,
    max totalheight=0.78\linewidth,
    center
}
\begin{tabular}{@{}l l r@{}}
\toprule
\textbf{Product} & \textbf{Nuclear reaction(s)} & \textbf{AIF records} \\
\midrule
$^{12}\mathrm{C}$ &
    $^{12}\mathrm{C}(n,n)^{12}\mathrm{C}$ & 1,022,619 \\
\cmidrule(lr){1-3}
$^{13}\mathrm{C}$ &
    \begin{tabular}[t]{@{}l@{}}%
        $^{13}\mathrm{C}(n,n)^{13}\mathrm{C}$\\
        $^{12}\mathrm{C}(n,\gamma)^{13}\mathrm{C}$\end{tabular}
    & 12,635 \\
\cmidrule(lr){1-3}
$\gamma$ &
    \begin{tabular}[t]{@{}l@{}}%
        $^{12}\mathrm{C}(n,\gamma)^{13}\mathrm{C}$\\
        $^{13}\mathrm{C}(n,\gamma)^{14}\mathrm{C}$\\
        $^{14}\mathrm{N}(n,\gamma)^{15}\mathrm{N}$\end{tabular}
    & 1,217 \\
\cmidrule(lr){1-3}
$^{14}\mathrm{N}$ &
    $^{14}\mathrm{N}(n,n)^{14}\mathrm{N}$ & 364 \\
\cmidrule(lr){1-3}
$^{4}\mathrm{He}\,(\alpha)$ &
    \multirow{2}{*}{$^{12}\mathrm{C}(n,\alpha)^{9}\mathrm{Be}$}
    & 77 \\
$^{9}\mathrm{Be}$ & & 72 \\
\cmidrule(lr){1-3}
$p$ &
    $^{14}\mathrm{N}(n,p)^{14}\mathrm{C}$ & 46 \\
\cmidrule(lr){1-3}
$^{14}\mathrm{C}$ &
    \begin{tabular}[t]{@{}l@{}}%
        $^{14}\mathrm{N}(n,p)^{14}\mathrm{C}$\\
        $^{13}\mathrm{C}(n,\gamma)^{14}\mathrm{C}$\end{tabular}
    & 46 \\
\cmidrule(lr){1-3}
$^{11}\mathrm{B}$ &
    \begin{tabular}[t]{@{}l@{}}%
        $^{12}\mathrm{C}(n,d)^{11}\mathrm{B}$\\
        $^{12}\mathrm{C}(n,np)^{11}\mathrm{B}$\end{tabular}
    & 2 \\
\bottomrule
\end{tabular}%
\end{adjustbox}
\end{minipage}
\endgroup

				\end{minipage}
			}{%
				\node[panel label]
				at (0.00,1.11) {(d)};
			}

		\end{minipage}%
	}

	\caption{(a) Schematic illustration of neutron-induced
		displacement damage and (b) subsequent defect
		evolution during thermal annealing in nitrogen-containing
		diamond. (c) Calculated nuclear and electronic
		stopping powers for carbon PKAs in diamond, with
		$E_x=10.67~\mathrm{keV}$ denoting the energy at which
		the stopping powers are equal. (d) PHITS-based
		neutron reaction-product ratios for AIF and Rabbit
		irradiation for 100 million source particles.}

	\label{fig:defects}
\end{figure}

Electron- and neutron-induced damage differ in the spatial distribution and inherent complexity of the resulting lattice defects. Energetic electrons primarily lose energy through electronic excitation and ionization, while elastic collisions with carbon nuclei predominantly produce isolated vacancy-interstitial (Frenkel) pairs \cite{Campbell2000ElectronDamage}. In contrast, neutron-induced PKAs can generate successive atomic displacements, resulting in spatially correlated defects and, under sufficiently energetic or high-fluence conditions, larger defect clusters \cite{Zhang2025NeutronDamage}. Although neutron irradiation also produces electronic excitation through the electronic stopping of recoiling carbon atoms, this mechanism is distinct from the direct electronic interactions of incident electrons. For an electron to directly displace a carbon atom and produce a Frenkel pair, sufficient kinetic energy must be transferred through elastic electron--nucleus scattering. Based on the adopted displacement threshold of $E_d=69.28~\mathrm{eV}$, an incident electron requires a minimum kinetic energy of approximately $294~\mathrm{keV}$ (neutron = $244~\mathrm{eV}$) under ideal head-on collision conditions \cite{Koike1992Displacement,Campbell2000ElectronDamage}. At comparable irradiation fluences, neutrons can produce more extensive and spatially clustered lattice damage in diamond than energetic electrons, which predominantly generate isolated Frenkel pairs, although the relative damage depends strongly on the incident particle energies and displacement cross sections \cite{Hainschwang2009Comparison,Campbell2000ElectronDamage,Angelone2021DiamondNeutron}.
The neutron-induced displacement mechanisms, carbon PKA stopping powers, and simulated neutron reaction-product distributions are illustrated in Fig.~\ref{fig:defects}.

\subsection{Thermal Annealing}
Thermal annealing enables mobile vacancy diffusion through the lattice, where vacancies are trapped by substitutional nitrogen, forming NV centers \cite{Davies1993VacancyComplexes}. Carbon self-interstitials become mobile at temperatures of approximately $400\,^{\circ}\mathrm{C}$, whereas isolated vacancies exhibit appreciable migration at temperatures near $700\text{--}800\,^{\circ}\mathrm{C}$ \cite{Iakoubovskii2003Annealing,Davies1993VacancyComplexes}. At these elevated temperatures, vacancies can recombine with interstitials, become trapped at substitutional nitrogen sites to form nitrogen-vacancy (NV) centers, or aggregate into divacancies and other defect complexes \cite{Davies1993VacancyComplexes,Deak2014NVFormation}.  The formation energy of NV- in Type Ib HPHT diamond with a donor-rich Fermi level $E_{\mathrm{f}} \approx 4.8~\mathrm{eV}$ is approximately 4.02 eV \cite{Deak2014NVFormation}.  Competing defects act as sinks that can reduce the fraction of vacancies/nitrogen available to form an NV center, notably, $\mathrm{N_2V}$ ($\approx 3.84~\mathrm{eV}$), $\mathrm{N_2}$ ($\approx 3.92~\mathrm{eV}$), and $\mathrm{V_2}$ ($\approx 5.99~\mathrm{eV}$). These formation energies are evaluated using a representative Fermi level which depends on the exact material and should not be held as universal constants. Additional defect types may reduce the efficiency of NV formation, such as vacancy clusters, recombination, etc., although analysis of these structures remains outside of the scope of this study. Following irradiation, the diamond samples were cleaned using a tri-acid cleaning procedure and subsequently vacuum annealed at \(800\,^{\circ}\mathrm{C}\) for \(2\text{--}3~\mathrm{h}\) under a pressure of approximately \(5\times10^{-7}~\mathrm{Torr}\). To account for potential batch-to-batch variations in the annealing process, one non-irradiated control sample was included in each annealing batch.
\subsection{Confocal Photoluminescence and ODMR}
\begin{figure}[!t]
	\centering

	\begin{minipage}[c][7.2cm][c]{0.60\linewidth}
		\centering

		\paneloverlay{\includegraphics[
		width=\linewidth,
		height=7.2cm,
		trim={0cm 0cm 0.6cm 0.0cm},
		clip,
		keepaspectratio
		]{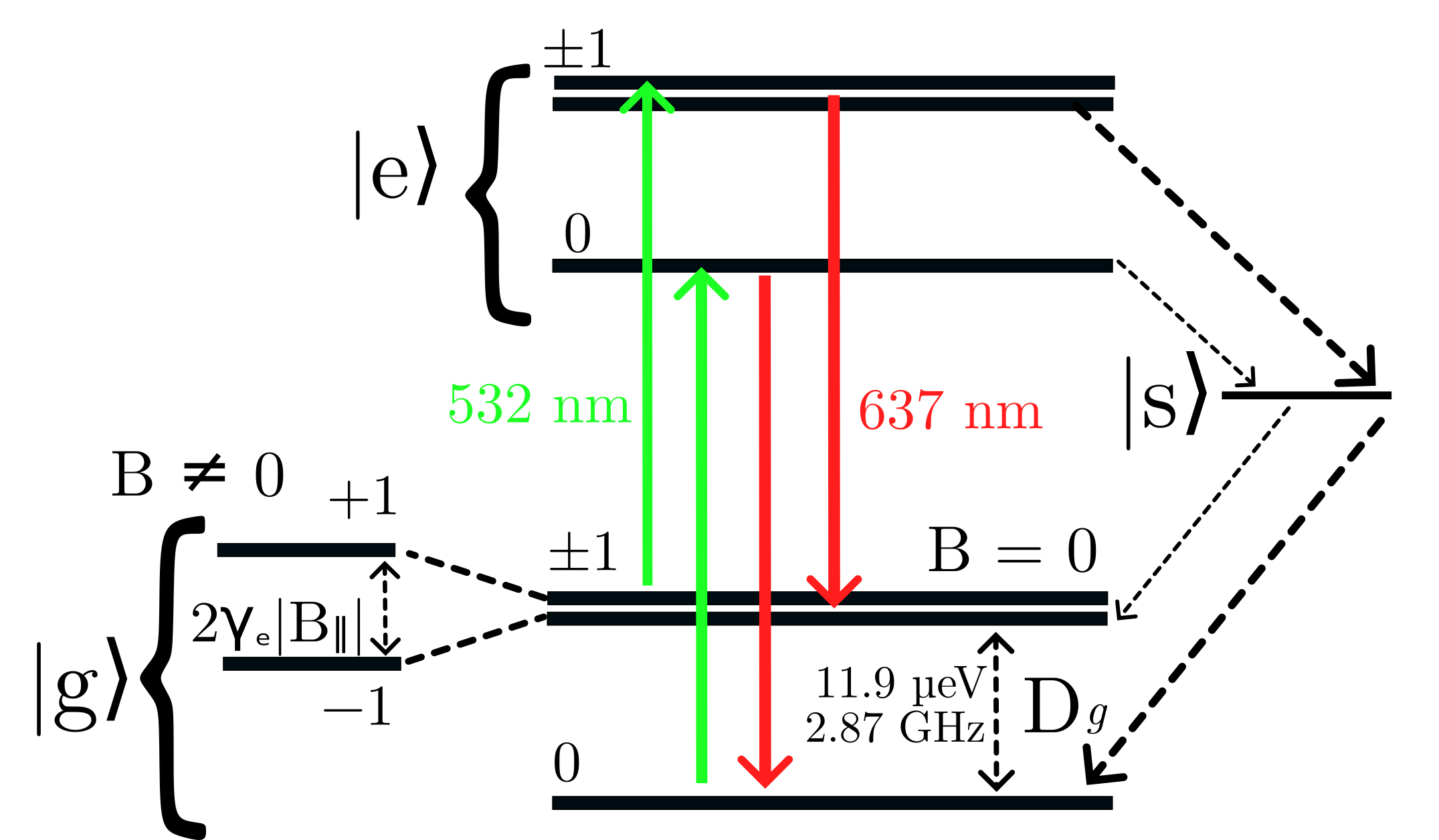}}{%
    \node[panel label] at (0.02,0.98) {(a)};
}

	\end{minipage}
	\hfill
	\begin{minipage}[c][7.2cm][c]{0.39\linewidth}
		\centering

		\begin{minipage}[c][3.5cm][c]{\linewidth}
			\centering

			\paneloverlay{\includegraphics[
			width=\linewidth,
			height=3.75cm,
			keepaspectratio
			]{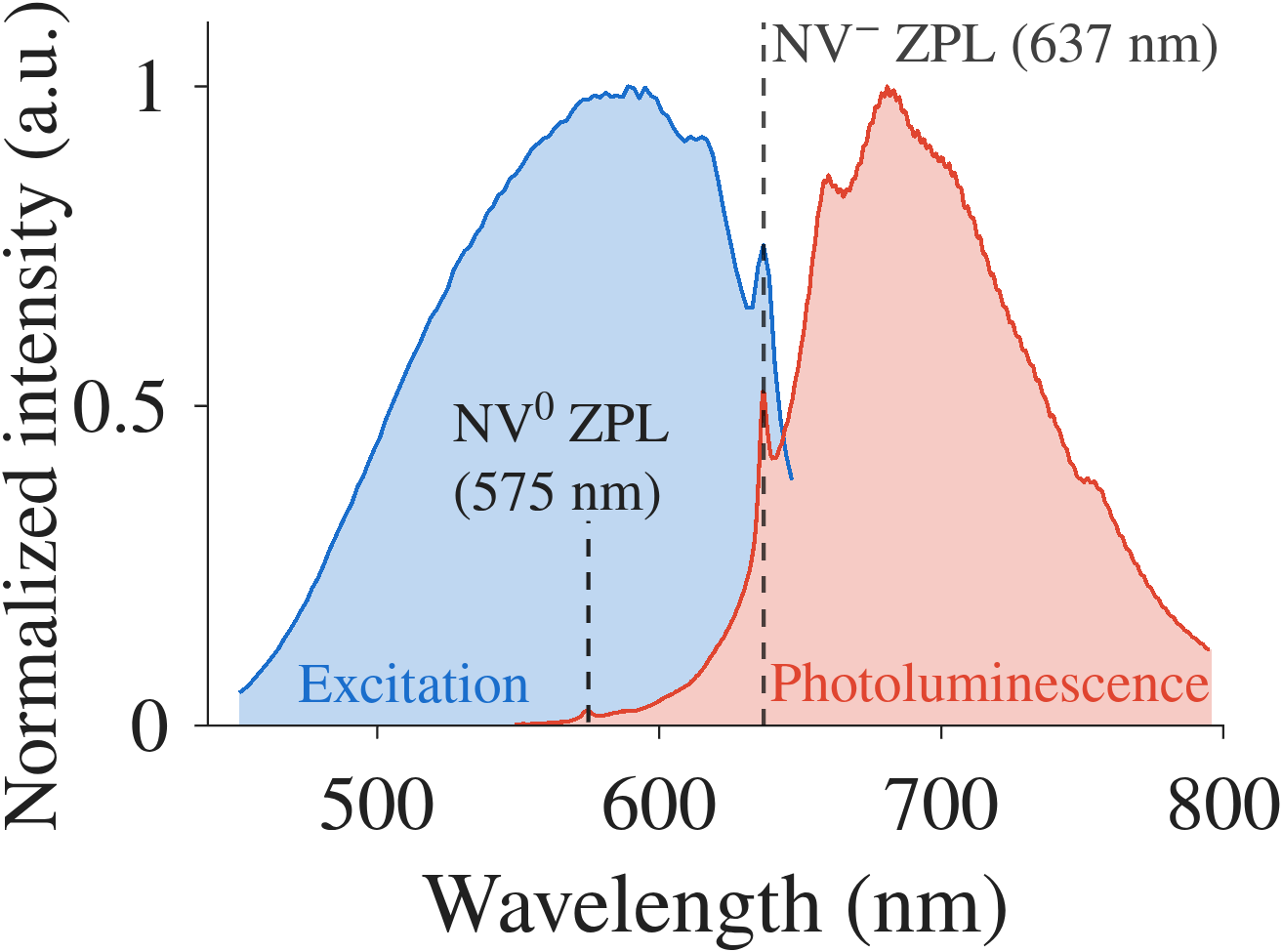}}{%
    \node[panel label] at (-0.15,0.98) {(b)};
}

		\end{minipage}

		\vspace{0.2cm}

		\begin{minipage}[c][3.5cm][c]{\linewidth}
			\centering

			\paneloverlay{\includegraphics[
			width=\linewidth,
			height=3.75cm,
			trim={0cm 0cm 0cm 0cm},
			clip,
			keepaspectratio
			]{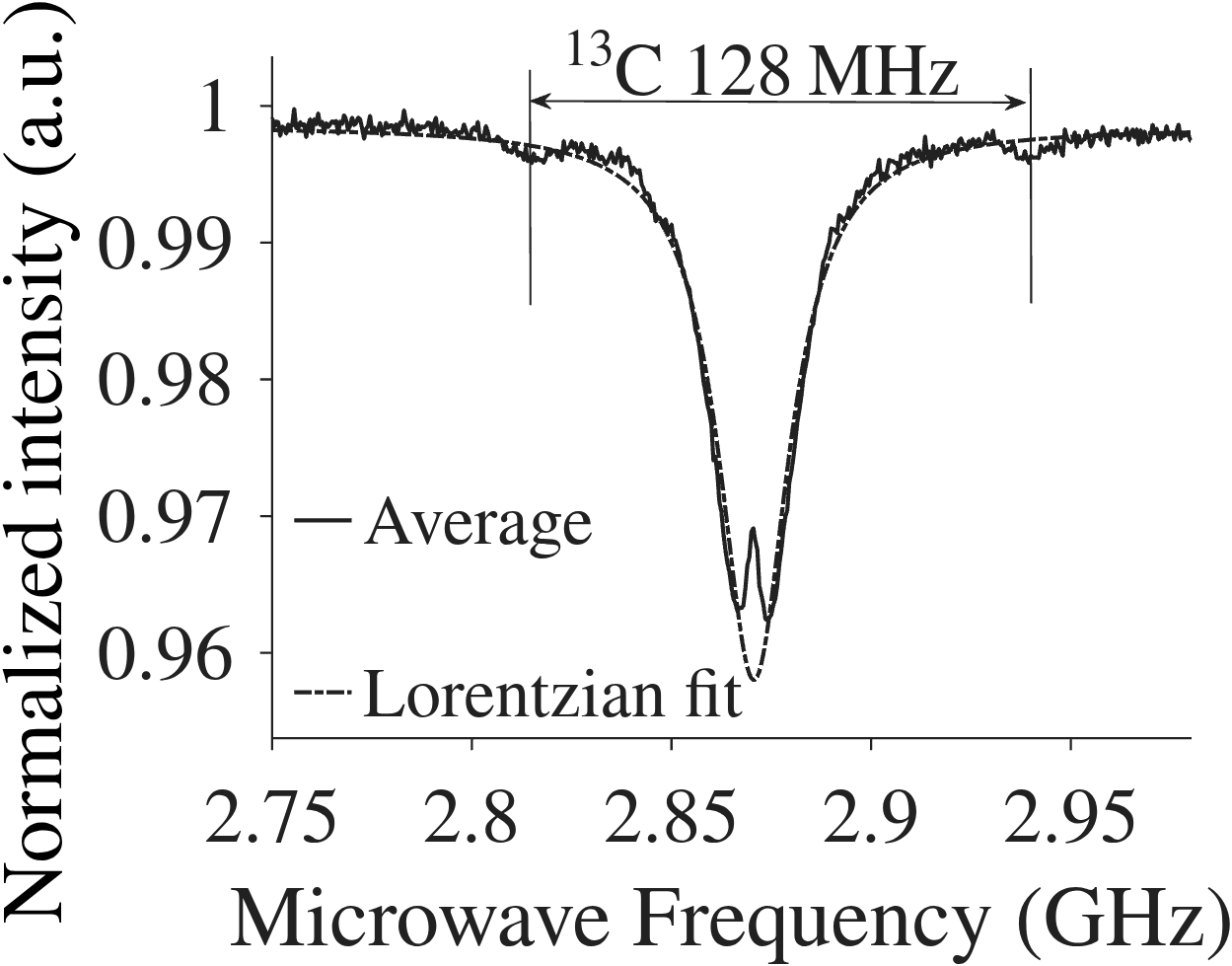}}{%
    \node[panel label] at (-0.15,0.98) {(c)};
}

		\end{minipage}

	\end{minipage}

	\caption{(a) Simplified energy diagram of the NV
		center response. Radiative transitions are marked
		as solid arrows, while non-radiative decays are
		marked as dotted arrows. Three groups are present:
		a ground state $\lvert g\rangle$, an excited state
		$\lvert e\rangle$, and a singlet state
		$\lvert s\rangle$. (b) Excitation and emission
		spectra of a diamond containing NV centers.
		(c) Single ODMR spectrum of NV center showing
		additional resonance features separated by
		approximately $128~\mathrm{MHz}$, consistent with
		hyperfine coupling to nearest-neighbor
		$^{13}\mathrm{C}$ nuclear spins.}

	\label{fig:energy}
\end{figure}

Photoluminescence (PL) is a nondestructive optical spectroscopy technique in which incident photons excite electronic states in a material, resulting in luminescence. In steady-state photoluminescence spectroscopy, continuous optical excitation promotes ground-state electrons,  $(\lvert 0,g\rangle,\lvert 1_{\pm}g\rangle)$ into higher energy states
$(\lvert 0,e\rangle,\lvert 1_{\pm}e\rangle)$. Subsequent de-excitation (emission) results in a secondary photon of lower energy than the excitation source being released \cite{Bebb1972_PhotoluminescenceTheory}.
In systems with multiple accessible excited states, electronic relaxation can occur non-radiatively, where excess energy is transferred to the lattice through the emission of a phonon, rather than a photon \cite{Swaraj2025_PhotoluminescenceSpectroscopy}. For NV centers in diamond, these transitions occur between localized defect states within the wide band gap. The characteristic electromagnetic radiation emitted by a substance, or more specifically, by a particular defect type, produces distinct bands in the emission spectrum. One prominent feature of defect-related emissions is the zero-phonon line (ZPL), which arises from purely electronic transitions without the involvement of lattice vibrations. In contrast, coupling of the transition to lattice vibrations leads to the formation of a phonon sideband, resulting in a broad emission continuum adjacent to the ZPL. For the NV\(^{-}\) center, radiative relaxation from the excited 3E manifold yields a zero-phonon line (ZPL) at 637 nm (1.945 eV) (Fig.~\ref{fig:energy}). On the other hand, for the NV\(^{0}\) center, a 575 nm (2.156 eV) ZPL is associated with the $^{2}A_{2}\rightarrow{}^{2}E$ transition.

Spatially resolved photoluminescence (PL) and optically detected magnetic resonance (ODMR) measurements were performed using a custom confocal microscope constructed around a Nikon TE2000-U inverted microscope. Optical excitation was provided by a \(532~\mathrm{nm}\) diode-pumped solid-state laser with an output power of approximately \(4.5~\mathrm{mW}\). The incident beam was reduced from approximately \(3.5~\mathrm{mm}\) to \(0.1~\mathrm{mm}\) using reducer lenses before passing through a polarization filter and acousto-optic tunable filter (AOTF). The AOTF provided rapid optical modulation  (rise time $1~\mu\text{s}/\text{mm}$) and selection of the first-order diffracted beam. The beam was subsequently expanded to approximately \(8~\mathrm{mm}\), (filling approximately 95\% of the objective pupil ), and reflected by a \(550~\mathrm{nm}\) cut-on dichroic mirror, and focused into the diamond using a Nikon $60\times$, 1.2-NA water-immersion objective. The laser power measured immediately before the objective was approximately $120~\mu\mathrm{W}$.

\begin{figure}
    \centering
    \includegraphics[
        width=\linewidth,
        trim={0cm 0.35cm 0cm 0cm},
        clip
    ]{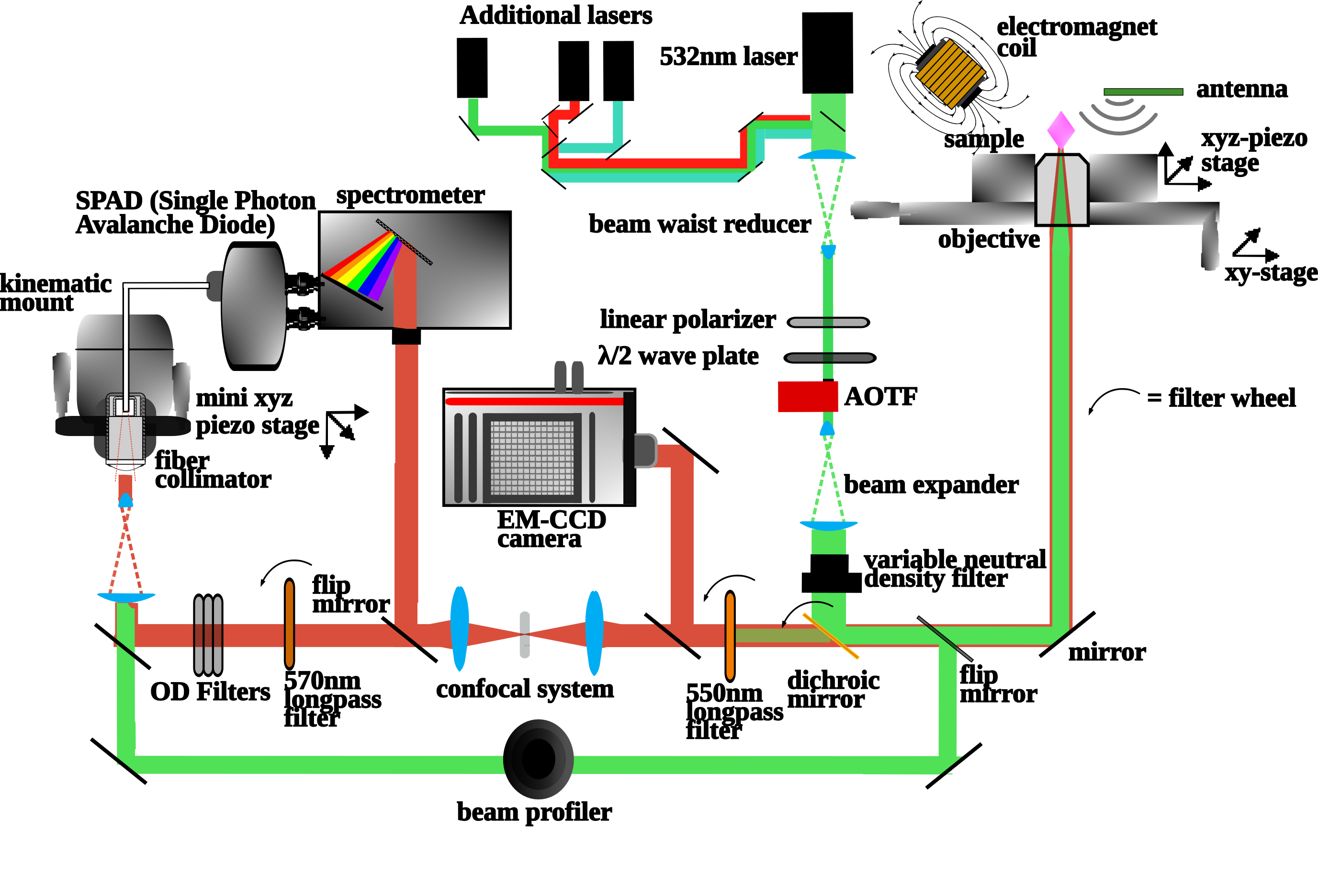}
    \caption{Optical path of the confocal scanning fluorescence microscopy setup with labeled components (not to scale). Flip mirrors can be removed from the light path.}
    \label{fig:optical_setup}
\end{figure}

Fluorescence was collected through the same objective and transmitted through the dichroic mirror and \(550~\mathrm{nm}\) and \(570~\mathrm{nm}\) long-pass filters to reduce reflected laser light. An electron-multiplying charge-coupled-device camera was used for wide-field sample alignment and identification of the diamond surface. For confocal detection, the fluorescence was directed through a relay-imaging system and a \(50~\mu\mathrm{m}\) pinhole, corresponding to approximately 1.29 Airy units at the \(637~\mathrm{nm}\) NV\(^{-}\) zero-phonon line. After spatial filtering, a flip mirror directed the signal either to a calibrated Ocean Optics FLAME spectrometer (FLAME-T-XR1-ES, \(200\text{--}1025~\mathrm{nm}\)) for wavelength-resolved PL measurements or to an Excelitas SPCM-AQRH-14-FC single-photon avalanche diode (SPAD) for photon-counting measurements. The SPAD was connected to a Swabian Time Tagger 20 for time-resolved photon measurements. All timing and sequencing were conducted using a Swabian PulseStreamer 8/2. A schematic of the confocal microscope optical configuration is shown in Fig.~\ref{fig:optical_setup}.

The diamond was positioned using a closed-loop three-axis piezoelectric stage (PI P-517.3CL) with lateral and axial travel ranges of \(200~\mu\mathrm{m}\) and \(20~\mu\mathrm{m}\), respectively. The stage was driven by a PI E-710 controller through an IEEE-488 interface using MATLAB and the PI General Command Set. Instrument control and data acquisition were coordinated using a custom MATLAB interface. For continuous-wave ODMR, microwave excitation was generated using a Siglent SSG3032X signal generator. When additional microwave power was required, the signal was amplified using a Mini-Circuits ZRL-3500+ amplifier. The microwave signal was delivered through a planar antenna \cite{Sasaki2016_BroadbandAntenna} positioned directly above the diamond and with a designed resonance near the \(2.87~\mathrm{GHz}\) NV\(^{-}\) ground-state resonance confirmed using a LibreVNA 2.0 vector network analyzer. A neodymium permanent magnet or an electromagnetic coil (L = 6.8 mH, Ø58 mm, and length = 18mm) mounted on a three-axis translation stage are available components of the apparatus that provide the static magnetic field, but were not used for the data presented. ODMR spectra were obtained by sweeping the microwave frequency while continuously recording the NV fluorescence intensity. The frequency step size was \(0.5~\mathrm{MHz}\), at a microwave generator output of \(0~\mathrm{dBm}\) with no external magnetic field applied. Each ODMR measurement consisted of 15 frequency sweeps, obtained from 3 sample positions containing five sweeps each.
For all optical measurements, a standard procedure was implemented to reduce variability in focal depth, sample positioning, and integration time. Prior to evaluating PL intensity, the laser was first focused on the diamond sample using the back reflected laser spot. Then, the laser was moved $2~\mu\mathrm{m}$ beneath the diamond surface. A 40,000 point $20\times20~\mu\mathrm{m}^2$ scan was conducted at five independent, non-overlapping positions in the diamond and the acquired signal was averaged to obtain the overall PL intensity of the sample (back-reflection focusing was repeated before each scan to account for tilt). PL intensity was defined as the background-subtracted count rate recorded using the Time Tagger 20. Pixel integration time was 10~ms, as determined by the dwell time of the piezoelectric stage. Background subtraction was performed using the intrinsic dark count of SPAD and the average count rate of a non-irradiated diamond sample.
\subsection{Raman Spectroscopy}
Raman Spectroscopy is a widely employed, well-established non-destructive evaluation technique for damage characterization in diamond. At room temperature, the first-order Raman line in single-crystal diamonds exists at $1332\,\mathrm{cm}^{-1}$. This line originates from the triply degenerate, zone-center optical phonon of $F_{2g}$ symmetry \cite{Solin1970DiamondRaman}. The position, linewidth, and intensity of this peak provide information about crystalline quality, lattice strain, and structural disorder \cite{Prawer2004DiamondRaman}.

Neutron irradiation introduces atomic displacements and lattice defects that can alter the vibrational properties of diamond. Depending on the accumulated damage, these modifications may produce shifts, broadening, and changes in the intensity of the characteristic $1332\,\mathrm{cm}^{-1}$ diamond Raman peak. Consequently, Raman spectroscopy provides a complementary characterization method for investigating radiation-induced structural defects alongside the methods outlined in this paper. In this work, Raman spectroscopy was performed on the diamond samples using a Photothermal mIRage Raman microscope with a 785 nm excitation laser.
\subsection{Electron Paramagnetic Resonance}

Electron paramagnetic resonance (EPR) is a magnetic resonance technique utilizing the magnetic moment of unpaired electrons. EPR is mainly used to detect and qualitatively and quantitatively describe unpaired electrons originating from lattice defects. The $\mathrm{NV}^{-}$ and $\mathrm{NV}^{0}$ both exhibit an EPR signal. However, the $\mathrm{NV}^{-}$ does not require continuous optical illumination \cite{Doherty2013NVReview}. The other unpaired electron of particular interest in the selected diamond sample is the P1 center. The P1 center, also referred to as the C center, consists of a substitutional nitrogen atom. The $\mathrm{NV}^{-}$ center possesses an electronic spin of $S = 1$, while the P1 center is $S = 1/2$. Furthermore, P1 centers contribute to the surrounding paramagnetic spin environment, producing characteristic hyperfine features. When evaluating diamond, the integrated EPR signal can be used to estimate the concentration of paramagnetic defects, when properly calibrated against a reference. A bulk diamond plate containing approximately 2 ppm NV centers, obtained from Adámas Nanotechnologies, was used as the baseline reference for NV$^{-}$ center calibration.
Continuous wave (CW) electron paramagnetic resonance (EPR) spectroscopy was performed using a Bruker ESR5000 spectrometer at the Ohio State University CBC Magnetic Resonance Facility. All spectra were collected under non-saturating conditions and a modulation amplitude and frequency of 0.1 G and 100 kHz respectively. Diamond samples were mounted onto a custom Delrin sample holder and loaded into a 5 mm quartz EPR tube. All measurements were performed at RT with initial alignment of the wafer parallel to the magnetic field. A homemade goniometer was used to measure the orientation of the sample with respect to the external magnetic field. For spin quantitation all samples were aligned along the [1 1 0] face. The analysis was performed by subtraction of the baseline using IGOR Pro 9.00 and subsequent double integration of the individual spectra. The spin intensities of the NV centers at both the low and high-field signals were averaged together to correct for inconsistencies in the measurement.The NV$^-$ concentrations were determined using both direct comparison of the integrated NV$^-$ signal intensities and normalization to the integrated P1 signal intensity. In both methods, the concentrations were estimated relative to the 2~ppm NV$^-$ diamond standard.

\subsection{Spectrum-Weighted Displacement Damage Calculations}
To provide a damage-based basis for comparison with the measured optical response, neutron-induced displacement damage in diamond was estimated using displacements-per-atom (DPA) calculations. These calculations were used to approximate the concentration of irradiation-generated lattice defects available for subsequent vacancy--nitrogen complex formation during annealing, rather than to directly predict the final NV$^{-}$ center concentration. The neutron-energy spectra at the AIF and Rabbit irradiation positions were obtained experimentally by OSURR staff. Separate cross sections for the Norgett--Robinson--Torrens (NRT)-DPA and athermal recombination-corrected (arc) displacement models were obtained from ENDF-6 MF=3, MT=901, and MT=900, respectively. The AIF and Rabbit neutron energy spectra each consisted of 620 energy bins and were folded with the corresponding carbon displacement cross sections. The evaluated displacement cross sections
were integrated over each neutron-energy interval
using the linear--linear interpolation specified
in the ENDF-6 evaluation, assuming constant differential neutron flux within each energy bin. The spectrum-averaged displacement cross section was calculated as
\begin{equation}
	\bar{\sigma}_{d,s}^{(m)}
	=
	\sum_i
	\frac{\Phi_{s,i}}{\Phi_{s,\mathrm{tot}}}
	\left\langle \sigma_d^{(m)} \right\rangle_i ,
\end{equation}

where $s$ represents the AIF or Rabbit irradiation
position, $m$ denotes the NRT or arc model,
$\Phi_{s,i}$ is the neutron fluence in energy bin $i$,
$\Phi_{s,\mathrm{tot}}$ is the total neutron fluence,
and $\left\langle \sigma_d^{(m)} \right\rangle_i$
is the evaluated displacement cross section
averaged over that energy interval. The DPA for each displacement model was calculated as \begin{equation}
	\mathrm{DPA}_{s}^{(m)}
	=
	\Phi_{s,\mathrm{tot}}
	\bar{\sigma}_{d,s}^{(m)}
	\times 10^{-24} \end{equation} The NRT-DPA provides an estimate of the initial displacement production, whereas the arc-DPA is the more appropriate estimate for surviving defects after prompt recombination.

\subsection{Carbon PKA Simulations}

\begin{figure}[!t]
	\centering

	\begin{minipage}[t]{0.49\linewidth}
		\centering

		\paneloverlay{\includegraphics[
		width=\linewidth,
		keepaspectratio
		]{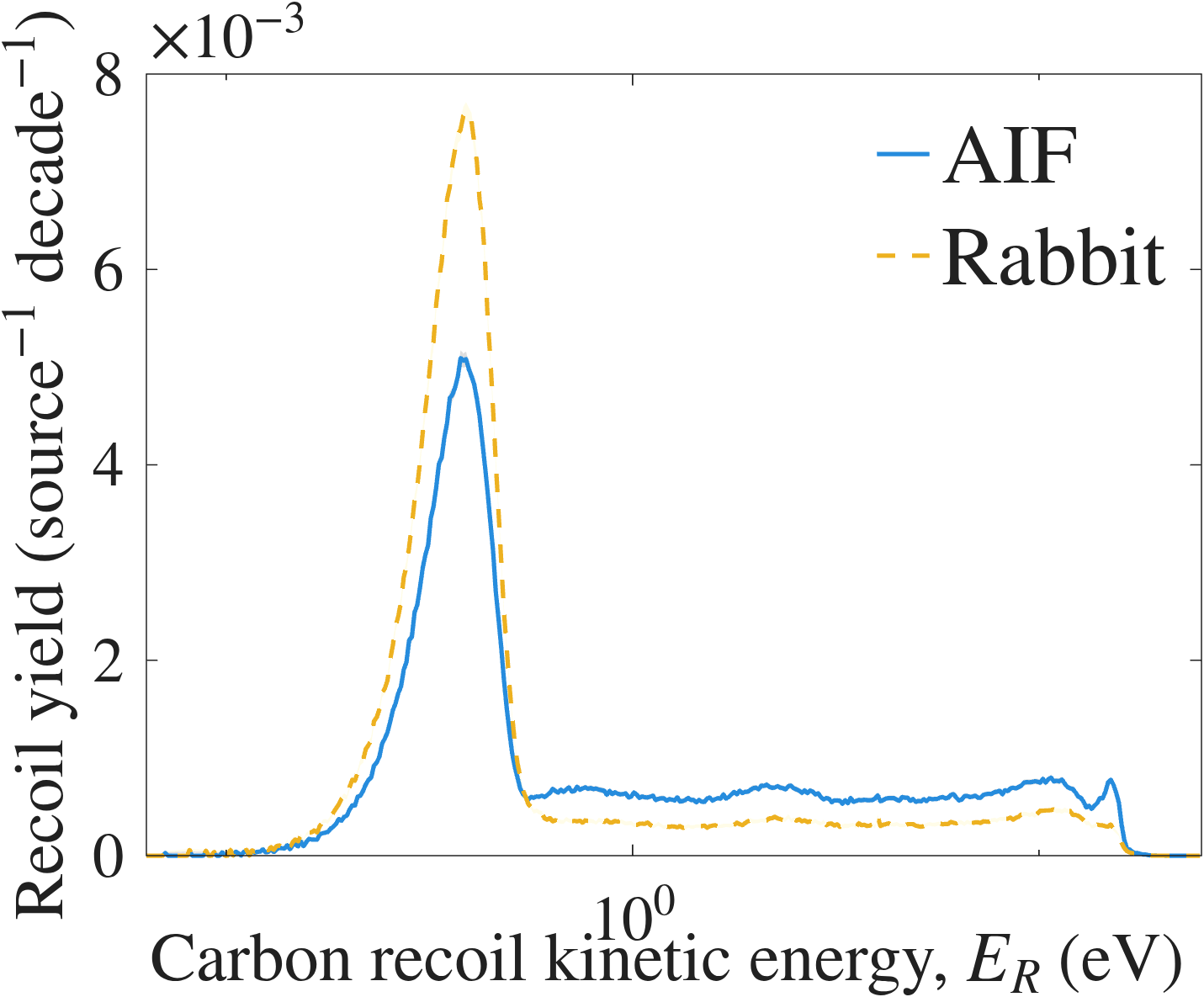}}{%
    \node[panel label] at (0.14,0.90) {(a)};
}

	\end{minipage}%
	\hfill%
	\begin{minipage}[t]{0.49\linewidth}
		\centering

		\paneloverlay{\includegraphics[
		width=\linewidth,
		keepaspectratio
		]{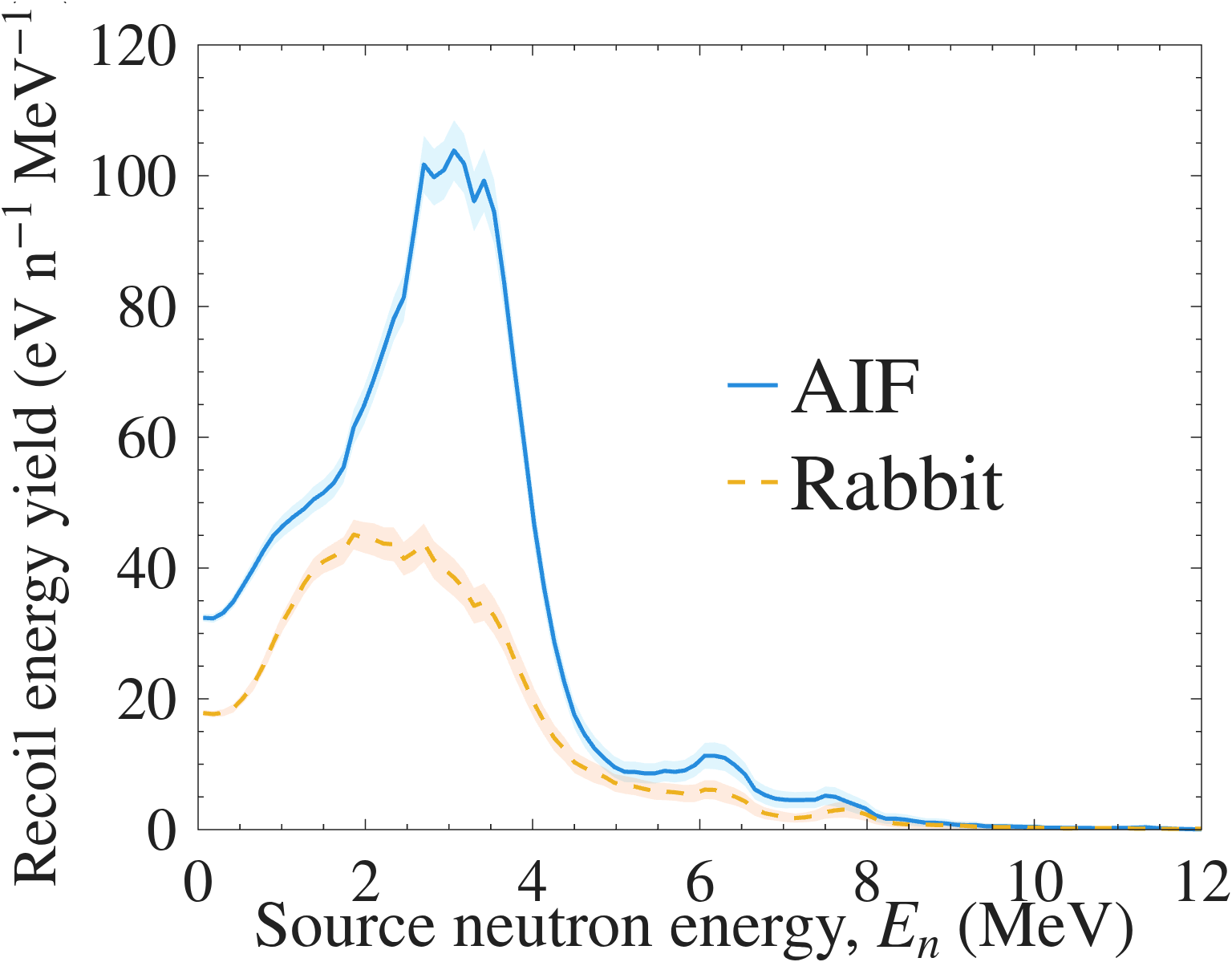}}{%
    \node[panel label] at (0.18,0.91) {(b)};
}

	\end{minipage}

	\caption{PHITS-calculated carbon recoil response
		for the AIF and Rabbit neutron spectra.
		(a) Carbon recoil yield per source neutron per
		decade of recoil kinetic energy.
		(b) Contribution of incident neutron energy to
		the total carbon recoil kinetic-energy production.
		Each simulation consisted of $1\times10^8$
		source neutron histories.}

	\label{fig:pka_spectra}
\end{figure}

Carbon primary knock-on atom (PKA) production was
evaluated using the Particle and Heavy Ion Transport
code System (PHITS 3.35), a Monte Carlo particle
transport code \cite{Sato2024_PHITS}.
The experimentally obtained AIF and Rabbit neutron
energy spectra, consisting of 620 energy bins,
were used as source energy distributions. A
$3.0 \times 3.0 \times 0.3~\mathrm{mm^3}$ diamond
target with a density of $3.515~\mathrm{g\,cm^{-3}}$
and a nominal nitrogen concentration of 200 atomic ppm
was modeled under isotropic neutron irradiation using a centered spherical neutron source with a radius of $2.5~\mathrm{mm}$. The source employed \texttt{s-type=9},
\texttt{dir=iso}, and \texttt{totfact=1}.
Low-energy neutron recoil production was enabled
using \texttt{e-mode=2}, with elastic and nonelastic
reaction products recorded using
\texttt{[T-Product]} tallies. Each simulation consisted of $1\times10^8$ source
neutron histories, organized into 100 statistical
blocks of $1\times10^6$ histories.
Carbon recoil events and their corresponding
kinetic energies were extracted from the PHITS
recoil-product output. The recoil yield and
total recoil kinetic energy were normalized per
source neutron, with statistical uncertainties
calculated from the standard error across
independent simulation blocks.
The calculated carbon recoil distributions for
the AIF and Rabbit irradiation spectra are
presented in Fig.~\ref{fig:pka_spectra} where a prominent peak near 0.01 eV indicates that low-energy transfers dominate at both positions. Specifically, the Rabbit site produces relatively weak recoil energies, whereas neutrons at the AIF site give the carbon atoms much harder knock-on collisions.

\section{Results and Discussion}

\subsection{Calculated Displacement Damage}

\begin{table}[!b]
	\centering
	\caption{Calculated NRT- and arc-DPA values for
		diamond irradiation groups using spectrum-weighted
		DXS-2018 JEFF-3.3 carbon displacement cross sections.
		Displacement-equivalent concentrations represent
		modeled atomic displacements rather than measured
		vacancies or NV centers.}
	\label{tab:diamond_dpa_fluence}

	\renewcommand{\arraystretch}{1.15}
	\setlength{\tabcolsep}{4pt}
	\resizebox{\linewidth}{!}{%
		\begin{tabular}{lcccccc}
			\hline
			\noalign{\vskip 4pt}
			\shortstack{Fluence\\($\mathrm{n\,cm^{-2}}$)} &
			NRT-DPA &
			\shortstack{NRT\\equiv. (ppm)} &
			\shortstack{NRT equiv.\\($\mathrm{cm^{-3}}$)} &
			arc-DPA &
			\shortstack{arc\\equiv. (ppm)} &
			\shortstack{arc equiv.\\($\mathrm{cm^{-3}}$)} \\[3pt]
			\hline

			\multicolumn{7}{c}{\textbf{AIF spectrum}} \\
			\hline

			$1\times10^{15}$ &
			$7.66\times10^{-8}$ & $0.0766$ &
			$1.35\times10^{16}$ &
			$5.50\times10^{-8}$ & $0.0550$ &
			$9.70\times10^{15}$ \\

			$1\times10^{16}$ &
			$7.66\times10^{-7}$ & $0.766$ &
			$1.35\times10^{17}$ &
			$5.50\times10^{-7}$ & $0.550$ &
			$9.70\times10^{16}$ \\

			$5\times10^{16}$ &
			$3.83\times10^{-6}$ & $3.83$ &
			$6.75\times10^{17}$ &
			$2.75\times10^{-6}$ & $2.75$ &
			$4.85\times10^{17}$ \\

			$1\times10^{17}$ &
			$7.66\times10^{-6}$ & $7.66$ &
			$1.35\times10^{18}$ &
			$5.50\times10^{-6}$ & $5.50$ &
			$9.70\times10^{17}$ \\

			\hline
			\multicolumn{7}{c}{\textbf{Rabbit spectrum}} \\
			\hline

			$1\times10^{9}$ &
			$4.30\times10^{-14}$ & $4.30\times10^{-8}$ &
			$7.58\times10^{9}$ &
			$3.09\times10^{-14}$ & $3.09\times10^{-8}$ &
			$5.45\times10^{9}$ \\

			$1\times10^{11}$ &
			$4.30\times10^{-12}$ & $4.30\times10^{-6}$ &
			$7.58\times10^{11}$ &
			$3.09\times10^{-12}$ & $3.09\times10^{-6}$ &
			$5.45\times10^{11}$ \\

			$1\times10^{13}$ &
			$4.30\times10^{-10}$ & $4.30\times10^{-4}$ &
			$7.58\times10^{13}$ &
			$3.09\times10^{-10}$ & $3.09\times10^{-4}$ &
			$5.45\times10^{13}$ \\

			$1\times10^{15}$ &
			$4.30\times10^{-8}$ & $0.0430$ &
			$7.58\times10^{15}$ &
			$3.09\times10^{-8}$ & $0.0309$ &
			$5.45\times10^{15}$ \\

			\hline
		\end{tabular}
	}
\end{table}

\begin{figure}[!t]
	\centering
	\includegraphics[
	width=0.85\linewidth,
	trim=0 0 0 1,
	clip
	]{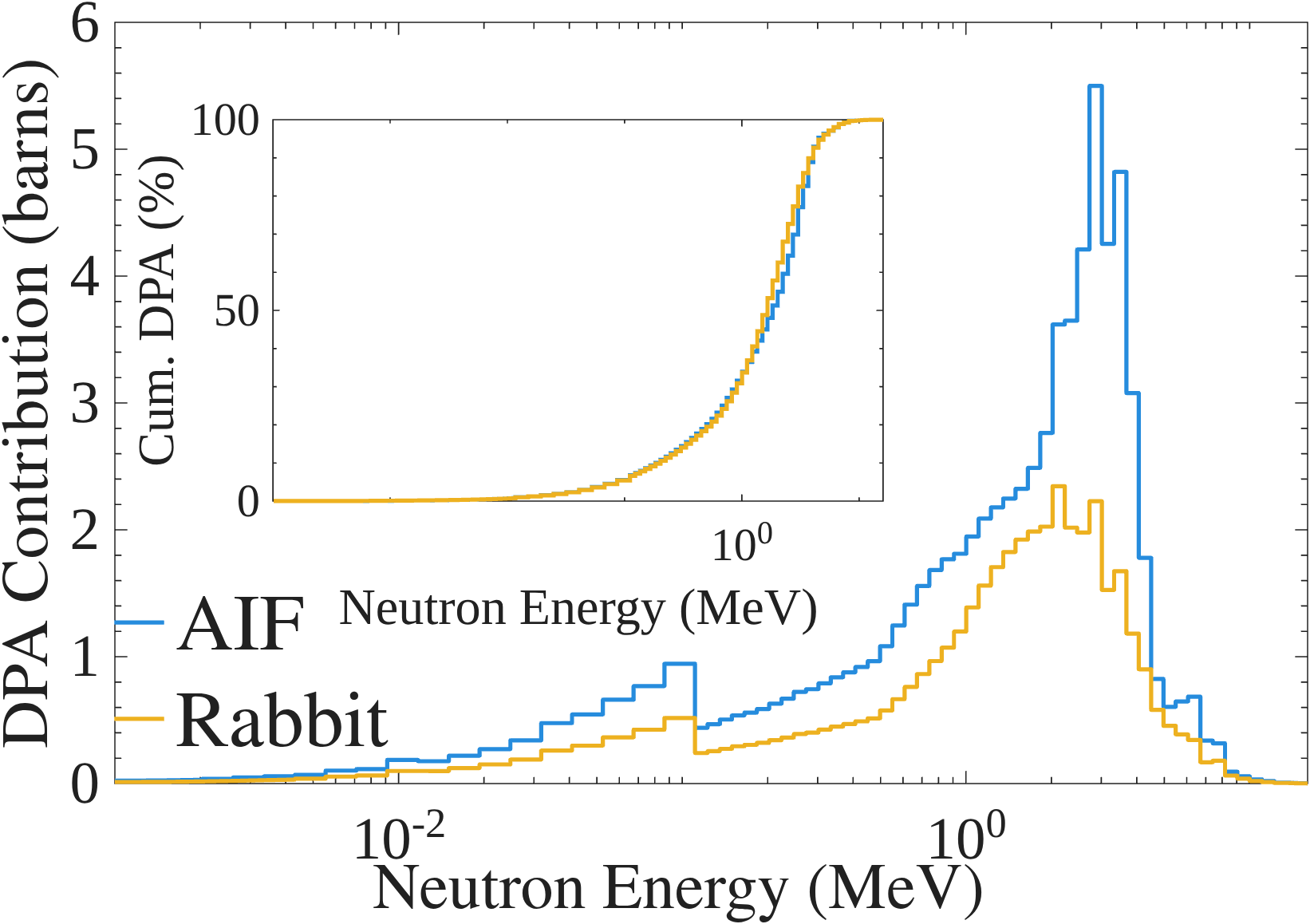}

	\caption{Energy-dependent contributions to the spectrum-averaged NRT displacement cross section for the AIF and Rabbit neutron spectra, calculated using evaluated carbon displacement cross sections. The main plot shows the contribution from each neutron-energy interval, expressed in barns, while the inset shows the cumulative percentage contribution to total NRT-DPA as a function of neutron energy.}
	\label{fig:dpainset}
\end{figure}

The calculated NRT- and arc-DPA values for the eight irradiation groups are summarized in Table~\ref{tab:diamond_dpa_fluence}. The spectrum-averaged NRT displacement cross sections were $76.58$ and $43.02~\mathrm{barns}$ for the AIF and Rabbit irradiation positions, respectively. The corresponding arc displacement cross sections were $55.03$ and $30.91~\mathrm{barns}$. At the common neutron fluence of $1\times10^{15}~\mathrm{n\,cm^{-2}}$, the AIF spectrum produced an NRT-DPA of $7.66\times10^{-8}$, compared with $4.30\times10^{-8}$ for the Rabbit spectrum. The corresponding arc-DPA values were $5.50\times10^{-8}$ and $3.09\times10^{-8}$, respectively. Thus, at equal total neutron fluence, the calculated displacement production for the AIF irradiation was approximately $78.0\%$ greater than that for the Rabbit irradiation. This difference results from the energy dependence of the carbon displacement-damage cross section and the different neutron-energy distributions at the two irradiation positions. In particular, the AIF spectrum contains a larger fraction of its total fluence in the epi- and fast-neutron energy regions that contribute most strongly to carbon displacement production, whereas a greater fraction of the Rabbit spectrum is concentrated at lower neutron energies with comparatively small displacement-damage cross sections. The energy-dependent contributions to the calculated NRT displacement cross sections and their cumulative distributions are shown in Fig.~\ref{fig:dpainset}.

The calculated carbon primary knock-on atom (PKA)
spectra provide additional context for the observed
difference in displacement production. The PHITS
simulations yielded $0.010353$ and $0.011025$
carbon recoils per source neutron for the AIF and
Rabbit spectra, respectively. 
Despite producing fewer carbon recoil events, the AIF spectrum generated a higher count-weighted mean PKA energy
of $29.94~\mathrm{keV}$, compared with
$14.68~\mathrm{keV}$ for Rabbit. The corresponding
total carbon recoil kinetic energies were
$309.97\pm1.30$ and $161.85\pm0.95~
\mathrm{eV}$ per source neutron, respectively,
representing an approximately $1.92$-fold increase
for AIF. Furthermore, recoils exceeding $100~\mathrm{keV}$
represented only $6.66\%$ and $3.56\%$ of the
total carbon recoil populations for AIF and
Rabbit, respectively, but accounted for
approximately $90.39\%$ and $89.65\%$ of their
respective total recoil kinetic energies.
Source neutrons with energies
$\geq0.1~\mathrm{MeV}$ contributed approximately
$98.91\%$ and $98.85\%$ of the total recoil
kinetic energy for AIF and Rabbit, respectively.
These results indicate that the higher-energy
portion of the neutron spectrum contributes
disproportionately to carbon recoil energy
production. However, the calculated recoil kinetic energy
does not directly represent displacement damage
energy or the concentration of surviving defects
following irradiation and annealing. Analysis of the spectrum-resolved displacement contributions revealed that thermal neutrons, defined here as having energies below 0.5 eV, accounted for approximately 48\% and 71\% of the incident neutron fluence in the AIF and Rabbit spectra, respectively. Despite their substantial contribution to total fluence, thermal neutrons accounted for only 0.0074\% and 0.0196\% of the calculated NRT-DPA, respectively. Similarly, thermal-neutron contributions to arc-DPA were 0.0083\% and 0.0220\%. The nonzero thermal-neutron DPA contributions may arise from neutron-capture reactions, such as $^{12}\mathrm{C}(n,\gamma)^{13}\mathrm{C}$ and $^{13}\mathrm{C}(n,\gamma)^{14}\mathrm{C}$, which can generate energetic nuclear recoils. Nitrogen absorption through $^{14}\mathrm{N}(n,p)^{14}\mathrm{C}$ may also contribute to displacement damage, although this contribution is not explicitly included in the elemental-carbon DPA calculations.

\subsection{Fluence-Dependent Photoluminescence Response}
\begin{figure}[!t]
	\centering

	\begin{minipage}[t]{0.43\linewidth}
		\vspace{0pt}
		\centering

		\paneloverlay{\includegraphics[
		width=\linewidth
		]{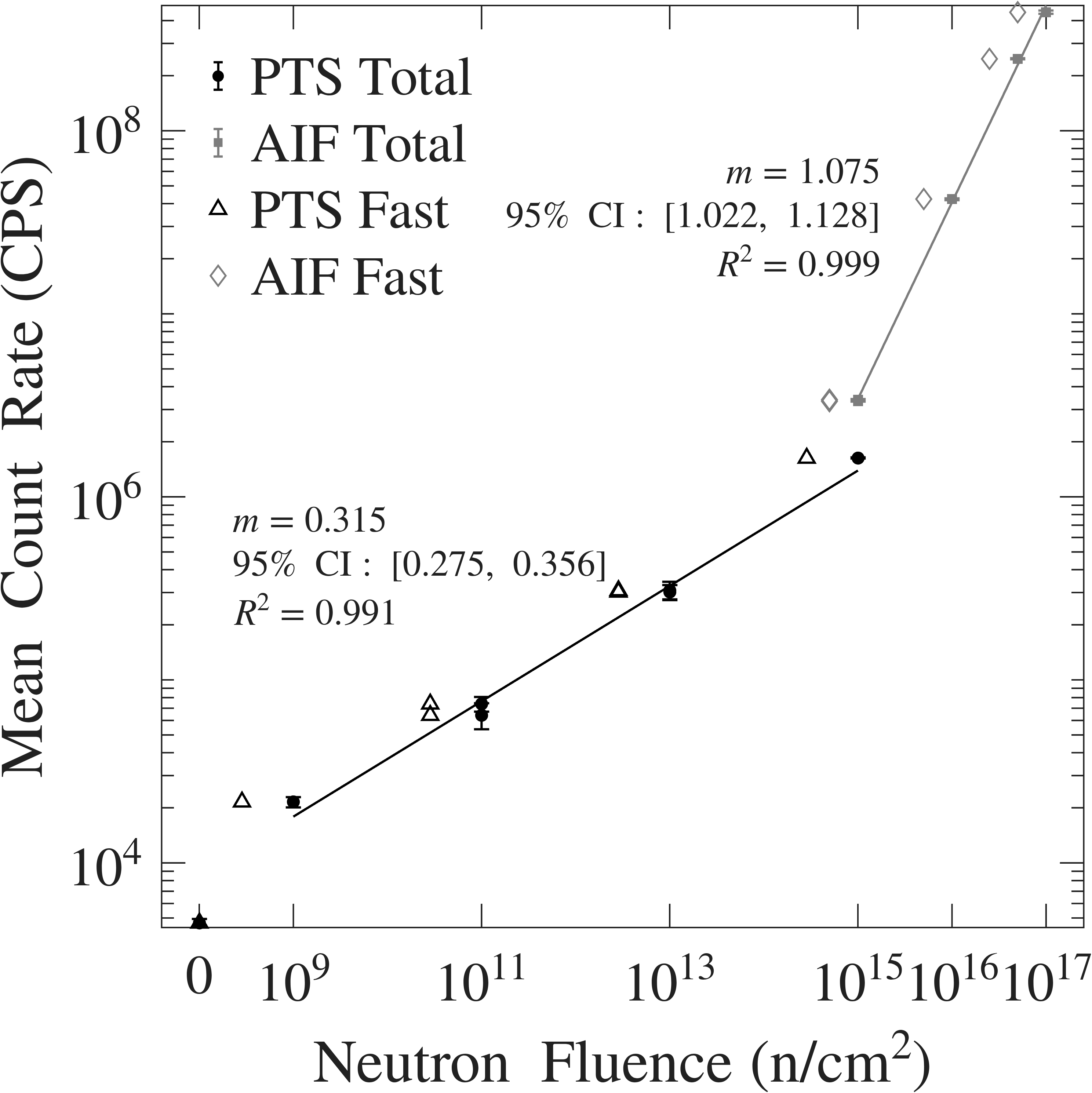}}{%
    \node[panel label] at (0.02,1.00) {(a)};
}

	\end{minipage}%
	\hfill%
	\begin{minipage}[t]{0.55\linewidth}
		\vspace{0pt}
		\centering

		\paneloverlay{\includegraphics[
		width=\linewidth,
		trim={5mm 2mm 80mm 2mm},
		clip
		]{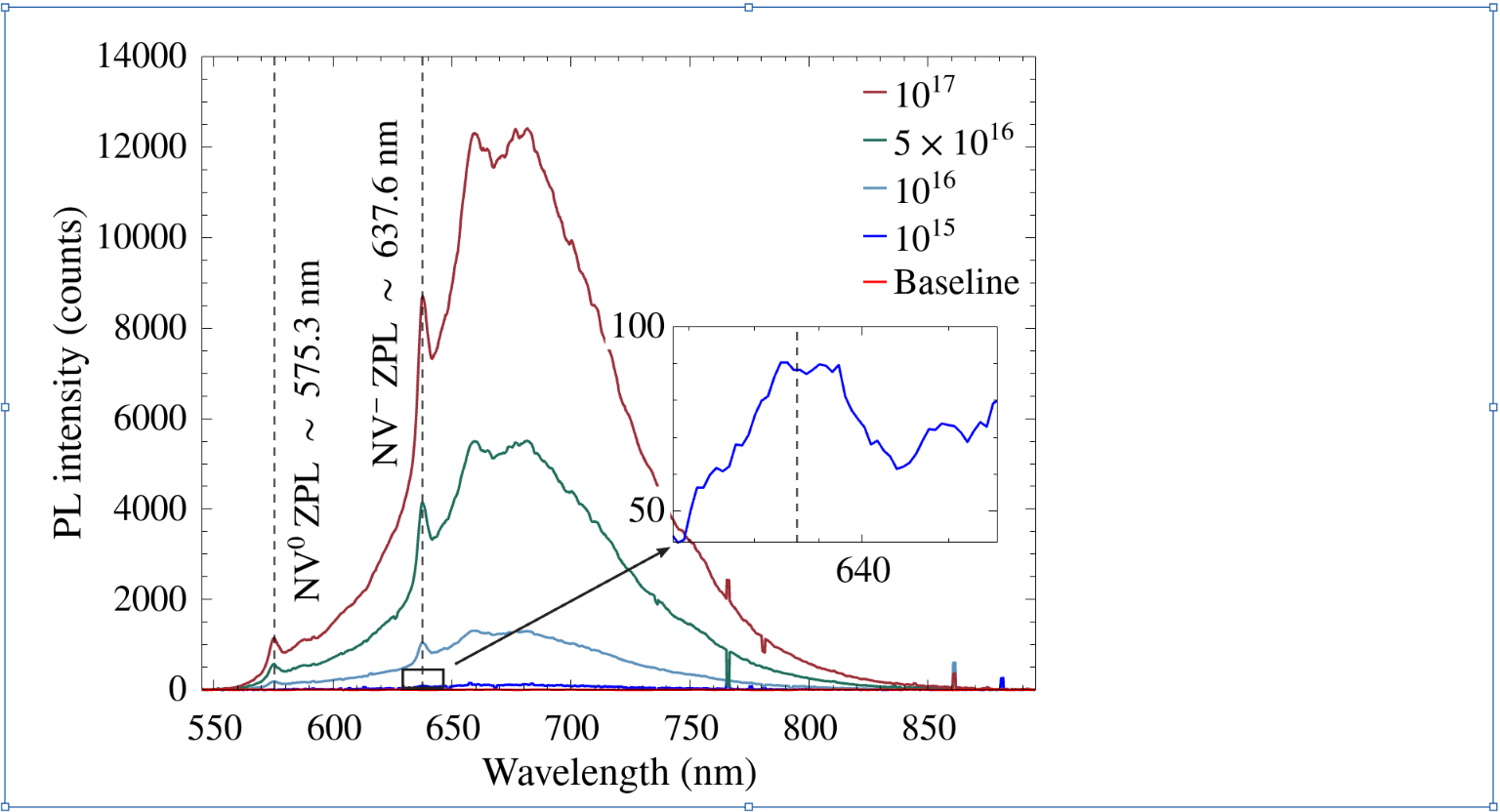}}{%
    \node[panel label] at (-0.02,0.98) {(b)};
}

	\end{minipage}

	\par\vspace{0.15cm}

	\paneloverlay{\includegraphics[
	width=0.36\linewidth
	]{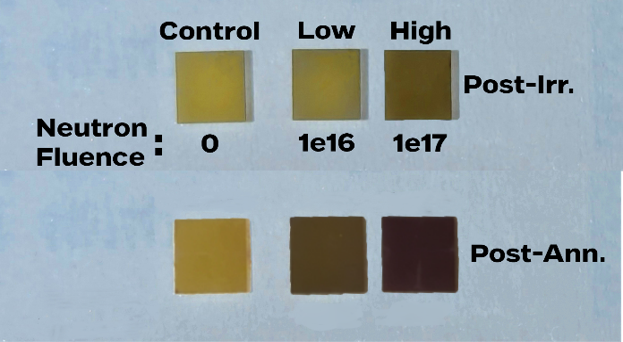}}{%
    \node[panel label] at (0.02,0.97) {(c)};
}

	\caption{(a) Fluence-dependent photoluminescence
		response. Vertical error bars represent the
		measurement uncertainty in fluorescence intensity.
		(b) Comparison of NV-associated emission spectra
		in the AIF regime. (c) Photographs of diamond
		samples before and after irradiation at various
		high fluence levels, as well as following annealing.}

	\label{fig:fluence_comparison}
\end{figure}

To investigate the relationship between neutron-induced defect formation and the optical response of diamond post-annealing, photoluminescence measurements were performed on the samples exposed to a wide range of neutron fluences. Following neutron irradiation and prior to thermal annealing, the diamond samples exhibited visible darkening associated with the visible spectrum \cite{Hainschwang2009Comparison}. In type Ib diamonds, this absorption is most commonly attributed to vacancy-related optical absorption \cite{Green2022,Iakoubovskii2003Annealing}. The characteristic optical signature of an isolated neutral vacancy ($V^0$) is the GR1 center, which has a ZPL at 741~nm \cite{Green2022}. In a nitrogen-rich sample, electrons donated by excess substitutional nitrogen can create an appreciable population of negatively charged vacancy states, referred to as the ND1 defect, which has a ZPL of approximately 394~nm \cite{Green2022,Kazuchits2022}. Additionally, a broad absorption band near 620~nm has been tentatively attributed to neutral vacancies in strained environments \cite{Iakoubovskii2003Annealing}. Following irradiation and subsequent thermal annealing, the photoluminescence response was evaluated, particularly the emissions associated with the NV$^-$ and NV$^0$ charge states. Following annealing, a distinctive shift toward reddish coloration was observed in heavily irradiated samples. The color shift can be attributed to a combination of NV-related visible absorption and photoluminescence induced by ambient illumination. Photoluminescence spectra were acquired using 532~nm laser excitation across the measured spectra as a function of neutron fluence, as presented in Fig.~\ref{fig:fluence_comparison}. The characteristic spectral features associated with NV centers confirm their presence in the annealed sample. Furthermore, the photoluminescence intensity was recorded for each irradiated diamond and compared with neutron fluence. The effective optical densities of the ND filters were determined using the measured NV emission spectrum to account for wavelength-dependent transmission. All photon count rates were corrected for ND filter attenuation and the detector dead time of 22 ns. The dead-time correction was less than 0.17\% for all measurements. As shown in Fig.~\ref{fig:fluence_comparison}, the fluorescence response exhibited a power-law dependence on neutron fluence, determined using linear regression on logarithmic axes. The fitted relationships follow
$I_{\mathrm{PL}}\propto\Phi^b$, where the regression yielded exponents of 0.315 ($R^2=0.991$) and 1.075 ($R^2=0.999$) for the Rabbit and AIF irradiation regimes, respectively. The unirradiated diamonds exhibited a baseline photoluminescence count rate of $4,692.47 \pm 258.52$~CPS.

A larger slope was associated with the AIF samples, potentially indicating a stronger fluence dependence over the selected range. The observed difference may be partially associated with the neutron-energy distributions and consequent displacement damage differences between the two locations. At the common fluence point of $1\times10^{15}~\mathrm{n\,cm^{-2}}$, the measured PL intensity for the AIF was approximately 106\% greater than that measured for the Rabbit condition, compared to the NRT-DPA calculated increase of approximately 78\%. The difference in the measured fluorescence relative to the calculated displacement production suggests that the post-annealing response may not scale directly with initial displacement production. Furthermore, differences in NV$^{-}$ center formation efficiency between the two irradiation conditions at a fluence of $1\times10^{15}~\mathrm{n\,cm^{-2}}$ cannot be ruled out in the current dataset. It should be noted that the measured photoluminescence intensity does not directly quantify the concentration of NV centers specifically, as the optical response can potentially be influenced by charge-state distributions, competing defects, optical absorption, and collection efficiencies. The observed differences between the AIF and Rabbit positions highlight the potential influence of neutron spectral information on fluorescence-based neutron dosimetry. The differences in slope suggest that neutron-energy dependent calibration may be necessary to accurately relate measured fluorescence intensity to neutron fluence.

\subsection{Raman Characterization}

\begin{figure}[!t]
	\centering

	\paneloverlay{%
		\includegraphics[
		width=0.95\linewidth
		]{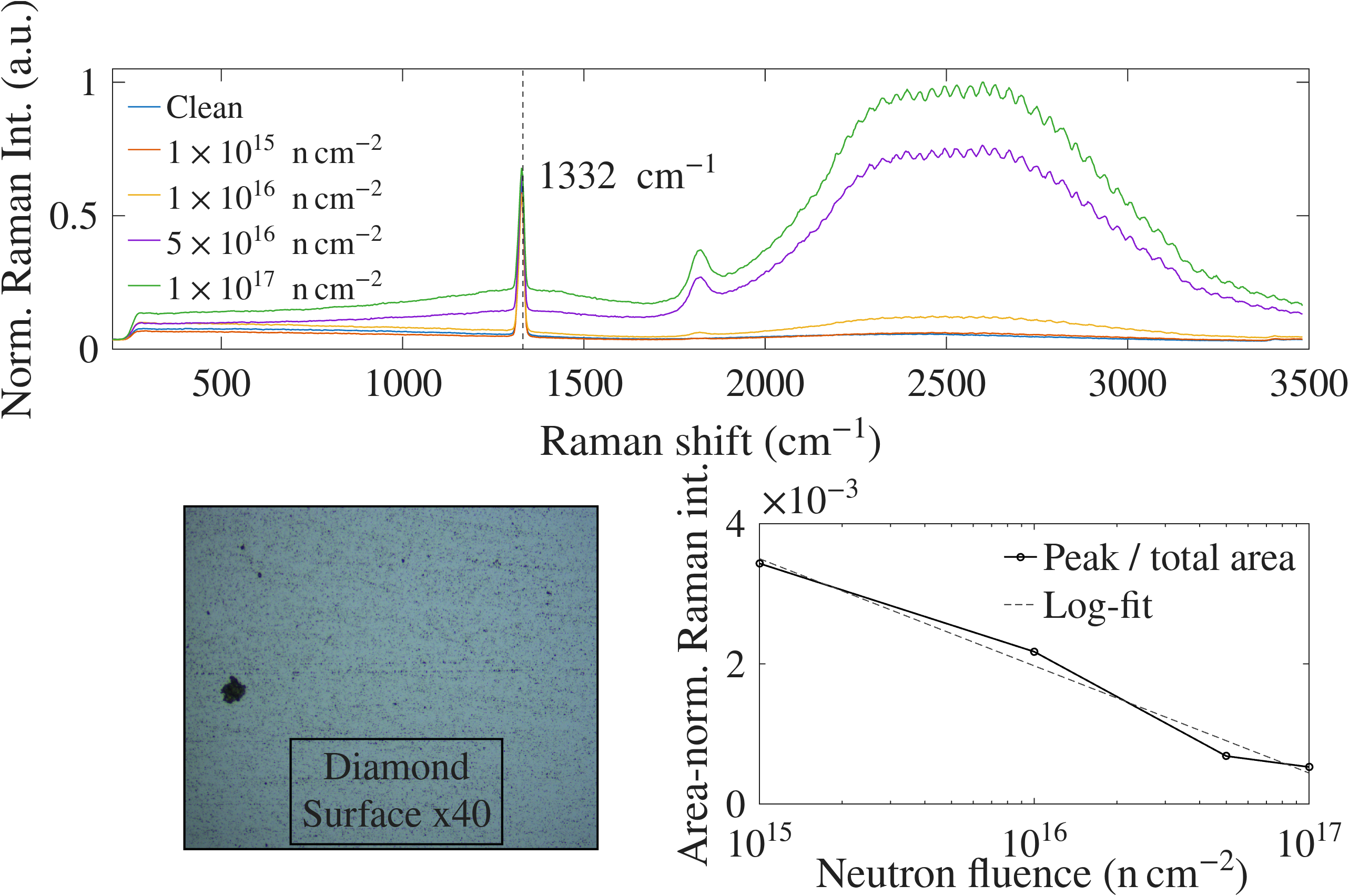}
	}{%

		\node[panel label] at (0.08,0.98) {(a)};

		\node[panel label] at (0.08,0.48) {(b)};

		\node[panel label] at (0.72,0.48) {(c)};
	}

	\caption{Raman characterization of neutron-irradiated
		HPHT diamond samples. (a) Full-range Raman spectra
		showing the characteristic diamond peak at
		$1332~\mathrm{cm}^{-1}$ and broadband spectral
		contributions. (b) Image of diamond surface at
		$40\times$ magnification. (c) Fluence-dependent
		area-normalized Raman peak response.}

	\label{fig:raman_fluence}
\end{figure}

Raman spectroscopy was performed to investigate the influence of radiation-induced damage on the diamond crystalline structure. The characteristic first-order diamond Raman peak at approximately 1332~cm$^{-1}$ was observed across all samples. The measured Raman spectra and corresponding area-normalized peak responses are presented in Fig.~\ref{fig:raman_fluence}. Additional spectral features were observed at high neutron fluences. A pronounced, broad band centered near 2600~cm$^{-1}$ was observed in the heavily irradiated samples. Under 785~nm excitation, this Raman shift corresponds to an emission wavelength of approximately 986~nm, coinciding with the zero-phonon line of the H2 center at 986.2~nm \cite{Wang2018}. The H2 center is associated with the negatively charged nitrogen-vacancy-nitrogen complex ($\mathrm{N_2V^-}$), which has previously been observed in irradiated and annealed diamonds \cite{Wang2018}. However, the broad spectral distribution observed in the present measurements does not exhibit a clearly resolved H2 zero-phonon line. Furthermore, intrinsic second-order diamond Raman scattering occurs near 2668~cm$^{-1}$ and may contribute to the measured response \cite{Solin1970DiamondRaman,Eesley1978}. Therefore, a possible contribution from H2-related photoluminescence cannot be excluded, although the origin of the broadband feature remains uncertain.
An additional spectral feature near 1800~cm$^{-1}$ was also observed in the AIF regime samples. Similar features have previously been reported in neutron-irradiated diamond following thermal annealing. Khomich et al. identified an irradiation-associated Raman band near 1800~cm$^{-1}$ that developed during annealing, with related features observed near 1814~cm$^{-1}$ in ion-implanted diamond \cite{Khomich2020}. Consequently, the observed feature may be consistent with irradiation-induced defect formation, although its specific origin cannot be determined conclusively from the present measurements alone.

The area-normalized intensity of the characteristic 1332~cm$^{-1}$ Raman feature decreased systematically with increasing neutron fluence. However, because the normalization includes the growing broadband spectral contribution, the observed decrease cannot be attributed to degradation of the diamond crystal structure specifically. No systematic peak shifts or broadening were resolved.

\subsection{ODMR Response}
\begin{figure}[!t]
 	\centering

 	\begin{minipage}[c]{0.69\linewidth}
 		\centering

 		\paneloverlay{\includegraphics[
 		width=\linewidth,
 		trim={0cm 0cm 2.8cm 0cm},
 		clip
 		]{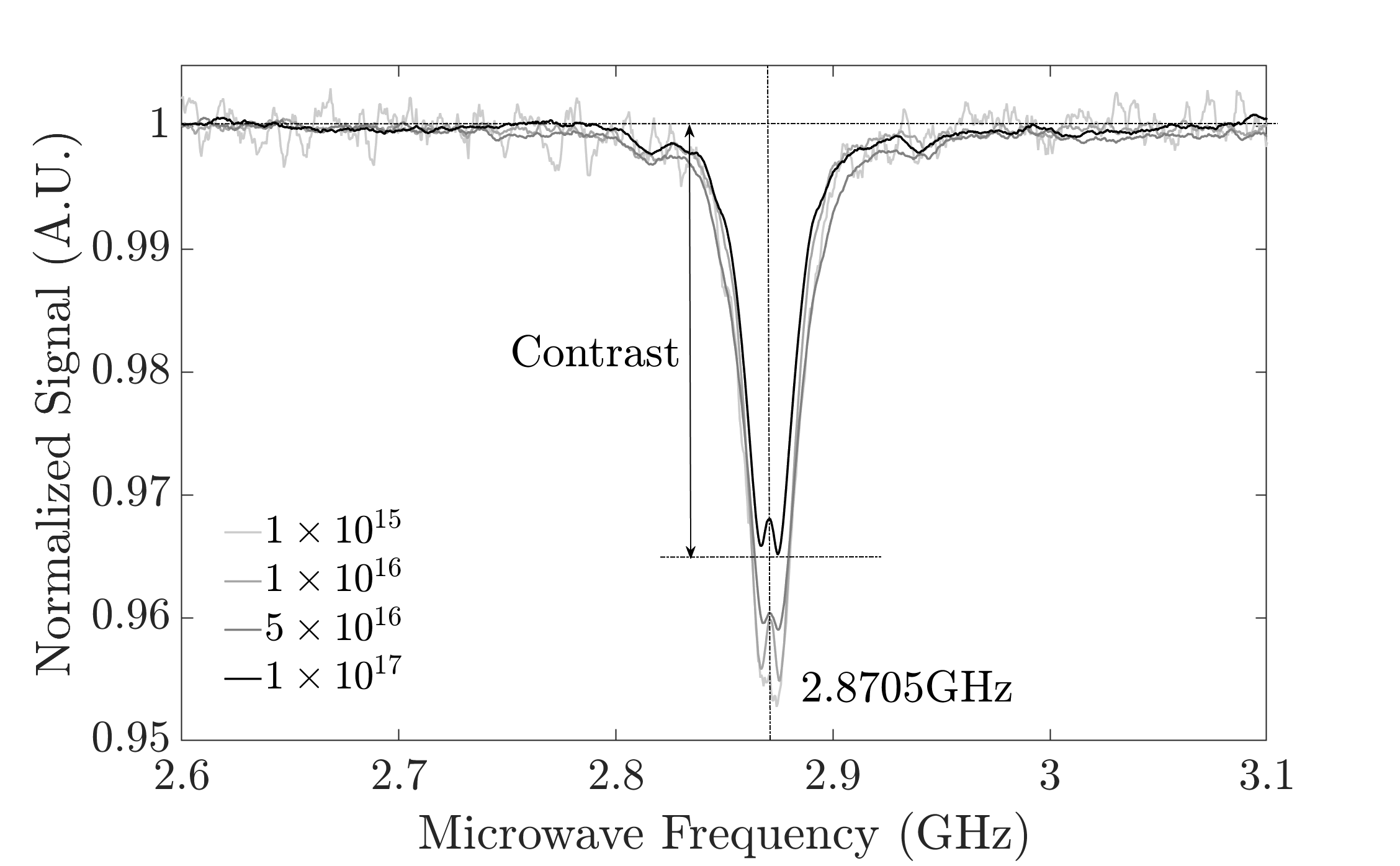}}{%
    \node[panel label] at (0.02,0.98) {(a)};
}

 	\end{minipage}%
 	\hspace{0.005\linewidth}%
 	\begin{minipage}[c]{0.29\linewidth}
 		\centering

 		\paneloverlay{\includegraphics[
 		width=\linewidth,
 		trim={0cm 0cm 0cm 0cm},
 		clip
 		]{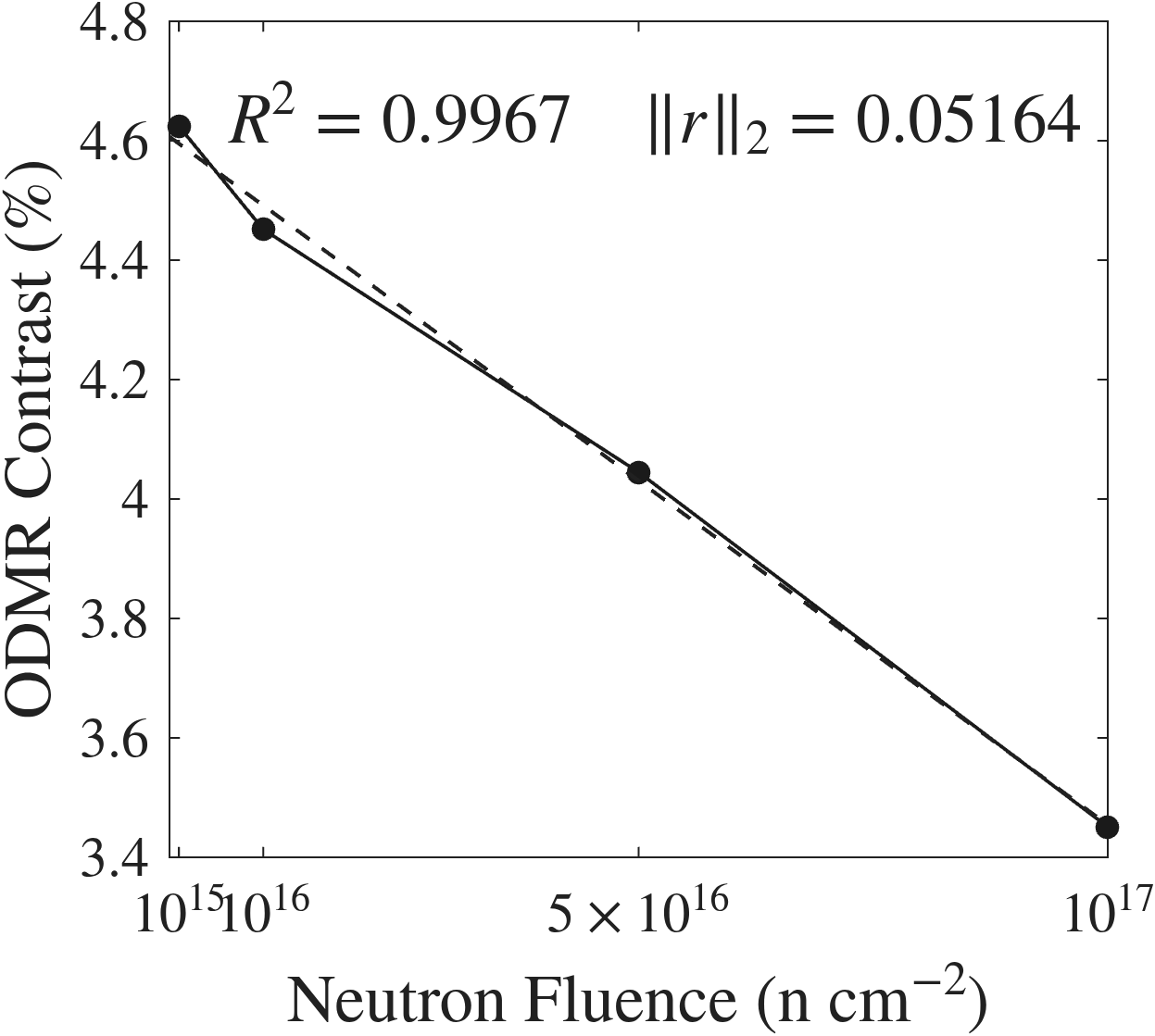}}{%
    \node[panel label] at (0.00,1.14) {(b)};
}

 	\end{minipage}

 	\caption{(a) Fluence-dependent ODMR contrast of
 		neutron-irradiated diamond samples following
 		thermal annealing. (b) Fluence-dependent average
 		ODMR contrast obtained from the two resolved
 		resonance minima.}

 	\label{fig:odmr_contrast}
 \end{figure}

In addition to the photoluminescence measurements, optically detected magnetic resonance (ODMR) spectra were acquired to investigate the influence of neutron damage on the spin-dependent fluorescence response of NV centers in diamond. ODMR contrast was the primary metric and was quantified as

\begin{equation}
	C = \frac{I_{\mathrm{off}} - I_{\mathrm{on}}}
	{I_{\mathrm{off}}} \times 100\%,
\end{equation}

where $I_{\mathrm{off}}$ represents the average off-resonance fluorescence intensity over the 2.6--2.8 GHz frequency range, and $I_{\mathrm{on}}$ represents the average fluorescence intensity of the two resolved ODMR resonance minima. Although no external magnetic field was applied, the observed splitting may arise from residual magnetic fields in the laboratory space. ODMR peak shifting and peak broadening were evaluated, although no systematic differences were observed. The AIF measurements indicated a decrease in ODMR contrast from approximately 4.62\% to 3.45\% over the neutron fluence range of $10^{15}$ to $10^{17}\,\mathrm{n/cm}^{2}$, corresponding to a reduction of approximately 1.17 percentage point. The measured ODMR spectra and fluence-dependent contrast values are presented in Fig.~\ref{fig:odmr_contrast}.
 A linear regression yielded $R^2 = 0.9967$, indicating a strong linear relationship between neutron fluence and ODMR contrast over the investigated range. The observed decrease in ODMR contrast may be explained by an increase in the optically sampled NV ensemble population at higher neutron fluences, potentially introducing greater heterogeneity in the local spin environment and reducing the ensemble-averaged contrast. If the NV$^{-}$ center density increases, dipolar interactions between neighboring NV centers
and other paramagnetic defects, including substitutional
nitrogen (P1 centers), may contribute to spin
dephasing and reduced ODMR contrast
\cite{Jensen2013LightNarrowing,Zhang2026NVDephasing,Eberle2026NVCoherence}. The contribution of additional fluorescence from NV$^0$ centers and other optically active defects,
which does not exhibit the same microwave-dependent
response as NV$^-$, may reduce the measured
ODMR contrast \cite{OlivaresPostigo2022NVContrast}.
Additional features exhibiting a frequency separation of approximately 128 MHz were observed in the ODMR spectrum, consistent with hyperfine coupling between $\mathrm{NV}^{-}$ electron spins and nearest-neighbor $^{13}\mathrm{C}$ nuclear spins \cite{Simanovskaia2013ODMR}.

\subsection{EPR Response}

\begin{figure}[!t]
	\centering

	\paneloverlay{%
		\includegraphics[
		width=\linewidth,
		keepaspectratio
		]{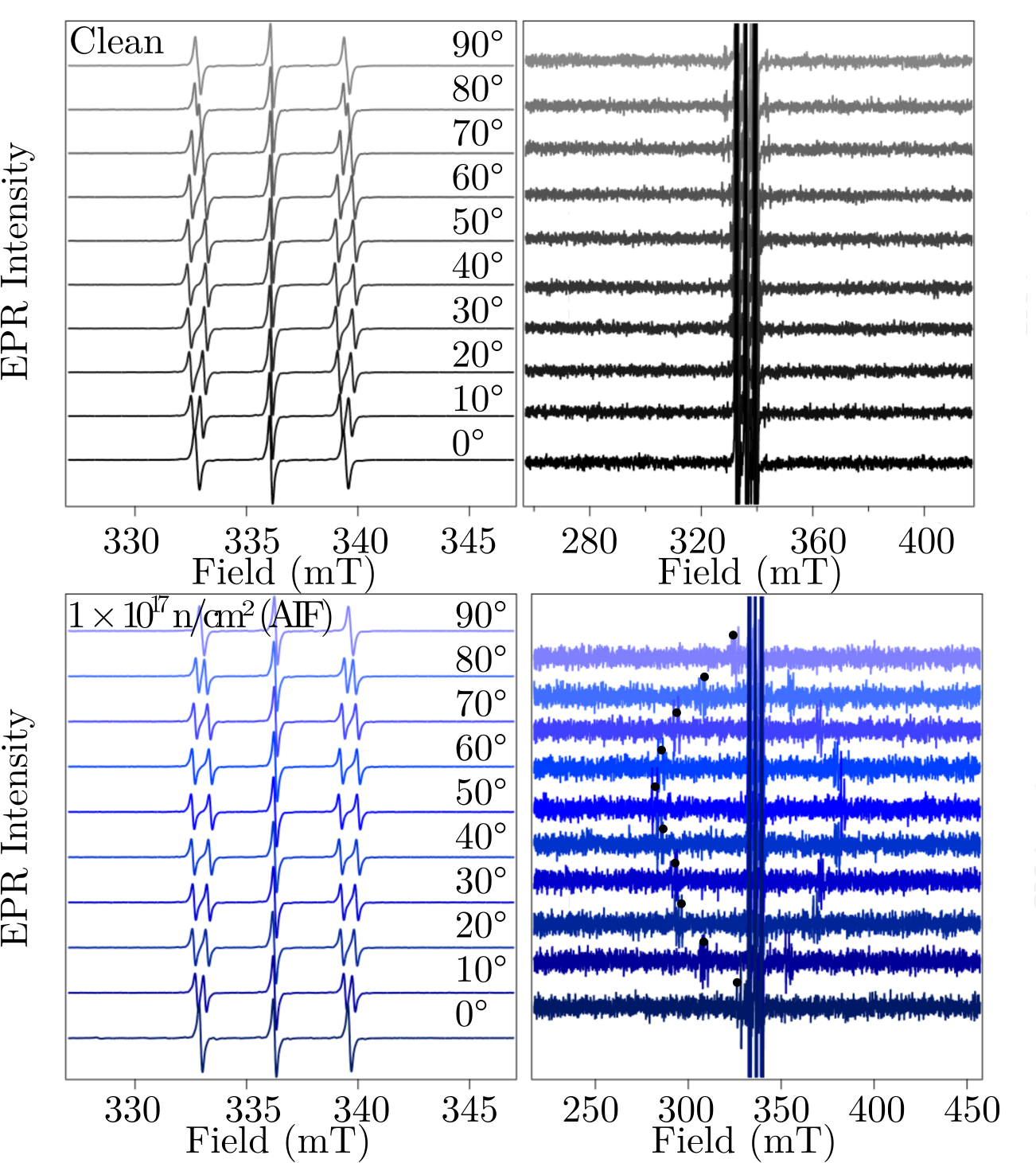}
	}{%

		\node[panel label] at (0.02,0.98) {(a)};

		\node[panel label] at (0.02,0.48) {(b)};
	}

	\caption{CW EPR spectra
		($\nu=9.44\,\mathrm{GHz}$,
		$P_{\mu\mathrm{w}}=4\,\mu\mathrm{W}$,
		$T=298\,\mathrm{K}$) of unirradiated diamond
		(a) and diamond irradiated to
		$1\times10^{17}\,\mathrm{n\,cm^{-2}}$ (b)
		at the indicated angles of the wafer with respect
		to the external magnetic field. The left
		spectra focuses on the P1 center. The right
		spectra focuses on the NV$^-$ center signals. Black dots indicate signals arising from NV$^-$ centers on the low-field side of the spectra.}

	\label{fig:EPRrotational}
\end{figure}

\begin{figure}[!t]
	\centering
	\includegraphics[width=0.75\linewidth]{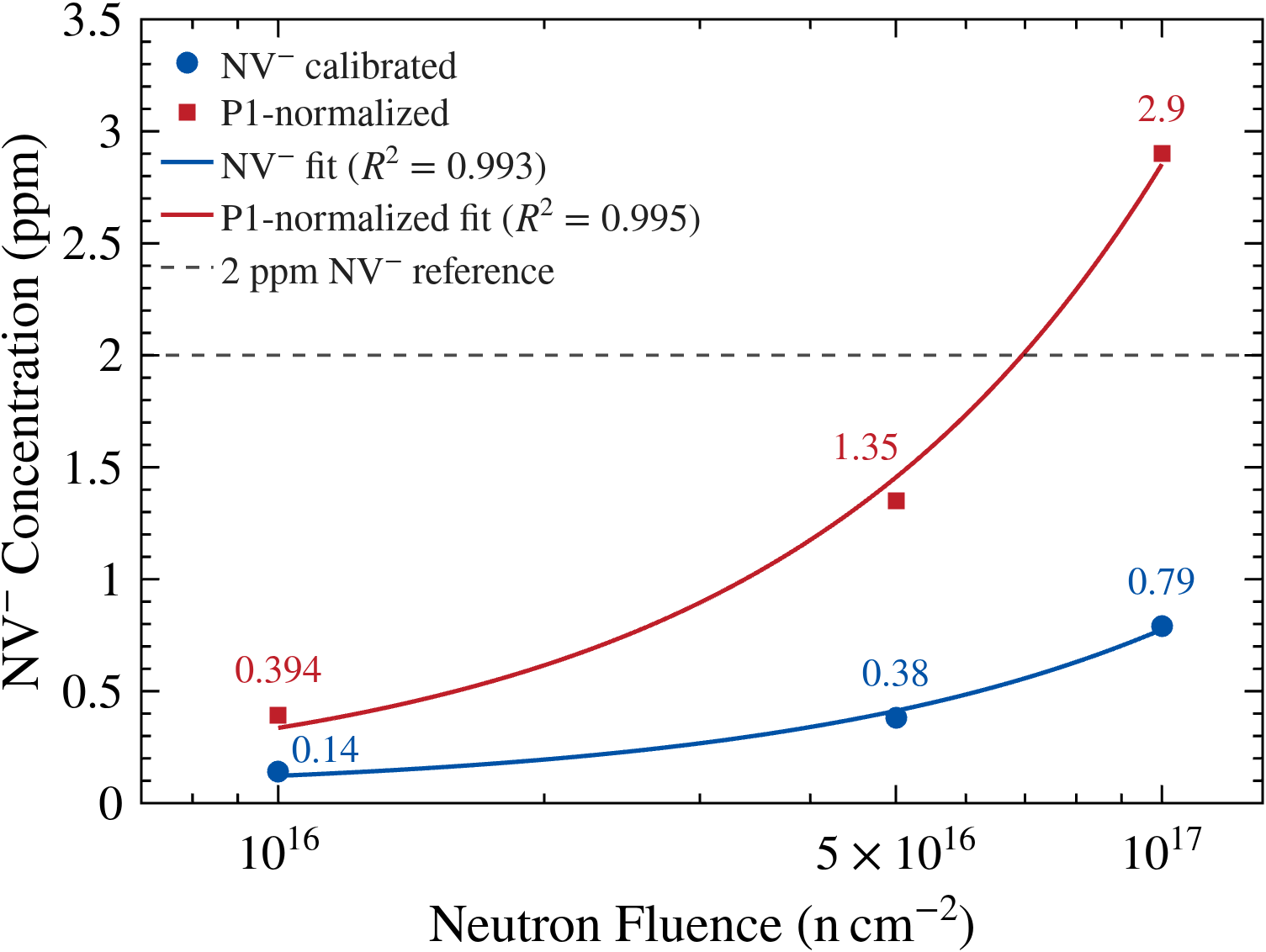}
	\caption{Fluence-dependent NV$^{-}$ concentrations
		determined using direct NV$^{-}$ signal calibration
		and P1-normalized spin quantitation for the AIF
		irradiation regime. Solid lines represent linear
		regressions with respect to neutron fluence.
		The dashed horizontal line represents the
		2~ppm NV$^{-}$ reference concentration.}
	\label{fig:EPRlinearity}
\end{figure}

Continuous wave (CW) electron paramagnetic resonance (EPR) spectroscopy was used to quantify the production of nitrogen vacancy (NV$^-$) centers in the irradiated diamond samples. In order to accurately identify and determine the number of NV$^-$ centers generated, a diamond standard with a known concentration of 2 ppm NV$^-$ centers was used. The $3\times3$ mm diamond wafer standard was initially aligned parallel to the external magnetic field and rotated $10^\circ$ at a time for a total of $90^\circ$ while recording the EPR spectrum. At $0^\circ$ the most intense signal centered at 336.2 mT with a 2:3:2 three-line splitting belongs to the P1 center (Fig.~\ref{fig:EPRrotational}). This substitutional nitrogen center has a spin of $S = \frac{1}{2}$ and hyperfine coupling ($A = 3.3$ mT) to the single nitrogen atom results in the observed three-line splitting. As the crystal is rotated around the axis, the three-line spectrum splits into multiple components with a ratio of 1:1:3:1:1 at $\sim45^\circ$ as a result of the anisotropic nature of the A-tensor. At $45^\circ$ the inner most spectral lines correspond to a hyperfine of $A = 2.9$ mT and the outer line corresponds to a splitting of $A = 3.7$ mT. Using the splitting patterns and values we conclude that when the wafer is aligned parallel to magnetic field, the field is aligned along the [100] orientation, while when aligned $45^\circ$ to the magnetic field the crystal is aligned along the [110] orientation. A less intense signal is observed on both the low- and high-field side of the spectrum that is assigned to the NV centers (Fig.~\ref{fig:EPRrotational}). The NV$^-$ center (also called the W15 center) is a $S = 1$ paramagnetic center which experiences hyperfine with a magnitude of $A \sim 2$ mT. The signals shift significantly across a range of 45 mT as the crystal is rotated from the (100) face to the (110). At the (110) crystal face, the signal reaches its maximal separation from the central lines belonging to the P1 center.
As a control for quantitation, identical experiments were performed with a non-irradiated clean diamond wafer. The spectra for the clean diamond replicate the angular dependence of the P1 center with the (100) face aligning with a $0^\circ$ orientation of the wafer with regard to the magnetic field. There were no observed signals that could be identified as NV centers in the clean diamond. To confirm the presence of NV$^-$ centers in the irradiated diamond samples, a diamond wafer irradiated with $1\times10^{17}$ fluence was measured using the same process. While the sample had the same expected P1 signal at $g = 2$, a small signal can be observed on both the low- and high-field sides of the spectrum. The angular dependence and the hyperfine splitting observed are consistent with the NV$^-$ standard, which confirm the presence of the nitrogen vacancy in the irradiated sample.
\begin{figure}[!t]
	\centering

	\paneloverlay{%
		\includegraphics[
		width=\linewidth,
		keepaspectratio
		]{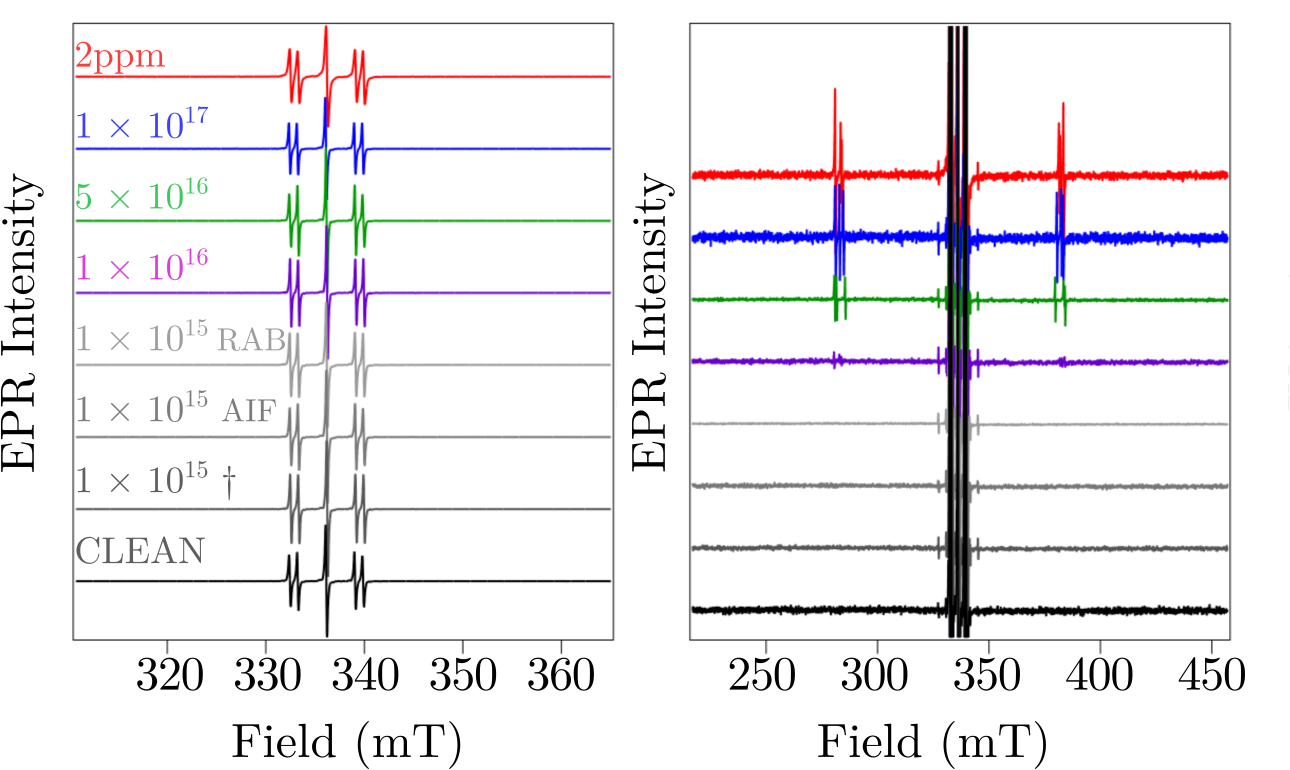}
	}{%

		\node[panel label] at (0.00,0.98) {(a)};

		\node[panel label] at (0.48,0.98) {(b)};
	}

	\caption{CW EPR spectra
		($\nu=9.44\,\mathrm{GHz}$,
		$P_{\mu\mathrm{w}}=4\,\mu\mathrm{W}$,
		$T=298\,\mathrm{K}$)
		of the 2~ppm NV$^-$ diamond reference,
		neutron-irradiated diamond samples, and the
		unirradiated control.
		(a) P1 center signals.
		(b) NV$^-$ center signals.}

	\label{fig:EPRall}
\end{figure}
\begin{table}[!b]
	\centering
	\caption{Estimated NV$^-$ center concentrations obtained
		using direct NV$^-$ signal calibration and P1-normalized
		spin quantitation relative to the 2~ppm NV$^-$ reference
		diamond.}
	\label{tab:EPRquantitation}
	\begin{tabular}{lccc}
		\toprule
		& NV$^-$ Signal & \multicolumn{2}{c}{NV$^-$ Concentration (ppm)} \\
		\cmidrule(lr){3-4}
		Sample & Intensity (a.u.) & NV$^-$ Calibrated & P1-Normalized \\
		\midrule
		$1\times10^{16}$ & 9.50 & 0.14 & 0.394 \\
		$5\times10^{16}$ & 26.2 & 0.38 & 1.35 \\
		$1\times10^{17}$ & 55.9 & 0.79 & 2.90 \\
		2 ppm NV$^-$ & 139 & 2.00 & 2.00 \\
		\bottomrule
	\end{tabular}
\end{table}
To quantify the NV$^-$ center concentration as a function of fluence, diamond samples of varying amounts of irradiation were measured. To maximize the accuracy of the analysis, the diamonds were aligned along the (110) face to isolate the NV center signals observed at low and high field. Since the signals corresponding to the NV$^-$ center are extremely sensitive to the orientation of the crystal, not all signals look identical. However, the integrated intensities for the NV$^-$ signals are independent of orientation, providing a reliable method for quantitation. All measured samples exhibited the characteristic P1 signal along the (110) face (Fig.~\ref{fig:EPRall}), and signals attributed to NV$^-$ centers are only detected down to a fluence of $1\times10^{16}$. The samples which had been irradiated with $1\times10^{15}$ fluence, were prepared using different methods to maximize signal, i.e. annealed, non-annealed, and Rabbit method, however, no signals were detected amongst these three signals. We believe the sensitivity may be improved using temperatures below room temperature. Further studies are underway to investigate this. The NV$^-$ concentrations were estimated using two calibration
methods relative to the 2~ppm NV$^-$ reference diamond. Firstly, direct
comparison of the NV$^-$ signal intensities and secondly, normalization
to the integrated P1 signal intensity. Both methods demonstrated
an increasing NV$^-$ concentration with neutron fluence
(Table~\ref{tab:EPRquantitation}). However, the P1-normalized
method assumes comparable P1 concentrations between the
irradiated samples and the reference diamond. Although all
samples were Type Ib HPHT diamonds with a manufacturer-specified
nitrogen concentration of $<200$~ppm, the absolute P1 concentrations
were not independently determined. The integrated P1 signal intensity among the three samples used
for NV$^-$ concentration quantitation exhibited a relative
standard deviation of approximately 0.72\%, supporting the
consistency of the relative P1 response across these fluences. As shown in Fig.~\ref{fig:EPRlinearity}, the estimated
NV$^{-}$ concentrations exhibited approximately linear
relationships with neutron fluence, with coefficients
of determination of $R^2=0.993$ and $R^2=0.995$
for direct NV$^{-}$ calibration and P1-normalized quantitation, respectively. The results of the analysis highlight the sensitivity of EPR measurements as a concentration of 394 ppb was measured on the lowest irradiated sample ($1\times10^{16}$) and a maximum concentration of 2.90 ppm in the highest irradiated sample ($1\times10^{17}$). We also note that this may be the lowest accurately determined concentration of NV$^-$ centers using CW EPR spectroscopy at this low of irradiation fluence. These measurements provide independent spectroscopic confirmation of neutron-induced NV$^-$ formation and demonstrate an increasing NV$^-$ concentration with total neutron fluence over the investigated range. These measurements provide independent spectroscopic confirmation of neutron-induced NV$^{-}$ formation and demonstrate an approximately linear increase in NV$^{-}$ concentration with total neutron fluence over the investigated range. Since the samples used for EPR quantitation were irradiated in the AIF position, this relationship is consistent with the near-linear power-law exponent of 1.075 obtained from the corresponding PL measurements. The agreement between these independent characterization techniques suggests that the increasing PL response is largely associated with the formation of additional NV$^{-}$ centers following neutron irradiation and thermal annealing.

\section{Conclusion}

Neutron irradiation of nitrogen-rich type Ib diamond followed by thermal annealing produces NV$^{-}$ centers whose concentration, as determined by EPR, increases approximately linearly with neutron fluence in the AIF irradiation regime. This relationship is consistent with the nearly linear, slightly superlinear power-law dependence observed in the corresponding photoluminescence measurements. Furthermore, the characteristic PL observed from the diamond was primarily that of the NV$^{-}$ color center, with comparatively weak contributions from the NV$^{0}$ center. The observed differences in PL intensity substantiate the influence of neutron energy on defect formation and the resulting optical response of the diamond. An important implication of these findings is the inherent energy selectivity of the displacement damage-based dosimetry method outlined in this work. Vacancy formation is primarily driven by neutron-induced knock-on collisions that exceed the carbon displacement threshold, whereas thermal neutrons transfer insufficient energy through elastic scattering to create vacancies. Consequently, the proposed approach is predicted to be effectively blind to thermal neutrons due to the dominant carbon displacement mechanism and a response preferentially weighted toward fast neutrons. This energy selectivity could be particularly advantageous in mixed-radiation fields, provided that the relationship between neutron energy, displacement damage, and subsequent NV-center formation is adequately characterized. The combination of a fluence-dependent optical response, intrinsic material radiation resistance, and millimeter-scale sensing elements supports the potential application of nitrogen-rich diamond as a passive, fluorescence-based neutron dosimeter for fission and fusion environments. Such detectors could enable spatially resolved neutron-fluence mapping in geometrically constrained regions without requiring electronic components at the sensing location during irradiation. Future work will focus on establishing neutron-energy-dependent calibration, evaluating the response under additional neutron energy spectra to further quantify energy selectivity across a broader range of irradiation conditions, and investigating the feasibility of active, in situ neutron detection.

\funding{This material is based upon work partially supported by the U.S. Department of Energy / National Nuclear Security Administration under Award Number(s) DE-NA0004196 and also partially sponsored by Helion Energy. Contribution by Y. Tong was supported by the U.S. Department of Energy, Office of Science, Basic Energy Sciences under Award DE-SC0020313. The content of the information was prepared as an account of work sponsored by an agency of the United States Government. Neither the United States Government nor any agency thereof, nor any of their employees, makes any warranty, express or implied, or assumes any legal liability or responsibility for the accuracy, completeness, or usefulness of any information, apparatus, product, or process disclosed, or represents that its use would not infringe privately owned rights. Reference herein to any specific commercial product, process, or service by trade name, trademark, manufacturer, or otherwise does not necessarily constitute or imply its endorsement, recommendation, or favoring by the United States Government or any agency thereof. The views and opinions of authors expressed herein do not necessarily state or reflect those of the United States Government or any agency thereof.}
\ack{
We thank the staff at The Ohio State University Oklo Nuclear Reactor Laboratory for their assistance with diamond irradiation. We thank Jack Lanza for the helpful discussions regarding defect generation simulations.}

\section*{Conflict of interest}
There are no conflicts to declare.

\section*{Data availability statement}
The data that support the findings of this study are
available upon reasonable request from the authors.

\bibliographystyle{unsrt}
\bibliography{references}
\end{document}